\documentclass[trackchanges, twocolumn]{aastex701}
\usepackage{CJKutf8}
\usepackage{amsmath}
\usepackage{xcolor}
\usepackage{graphicx}
\usepackage{subcaption}
\begin{document}

\title{Bridging Galaxy Formation and Cosmology: Infusing Empirical Knowledge from Galaxy Properties into Priors on $3\times 2$-point Analyses}

\author[orcid=0009-0002-7361-4073,sname='North America']{Zhengyangguang Gong (\begin{CJK}{UTF8}{gbsn}龚郑阳光\end{CJK})}
\altaffiliation{Corresponding author}
\affiliation{Department of Astronomy, University of Arizona, Tucson, AZ 85721, USA}
\email[show]{zgong@arizona.edu}

\author[orcid=0000-0003-1420-527X, gname=Andr\'{e}s, sname=Salcedo]{Andr\'{e}s N. Salcedo}
\affiliation{Department of Astronomy, University of Arizona, Tucson, AZ 85721, USA}
\email[]{}

\author[orcid=0000-0002-1667-6019]{João Rebouças}
\affiliation{Department of Astronomy, University of Arizona, Tucson, AZ 85721, USA}
\email[]{}

\author[]{Fabian Hervas-Peters}
\affiliation{Department of Astronomy, University of Arizona, Tucson, AZ 85721, USA}
\email[]{}

\author[]{Dhayaa Anbajagane}
\affiliation{Kavli Institute for Particle Astrophysics \& Cosmology, P. O. Box 2450, Stanford University, Stanford, CA 94305, USA}
\affiliation{Department of Astronomy and Astrophysics, University of Chicago, Chicago, IL 60637, USA}
\affiliation{Kavli Institute for Cosmological Physics, University of Chicago, Chicago, IL 60637, USA}
\email[]{}

\author[orcid=0000-0002-1894-3301]{Tim Eifler}
\affiliation{Department of Astronomy, University of Arizona, Tucson, AZ 85721, USA}
\affiliation{Department of Physics, University of Arizona, Tucson, AZ 85721, USA}
\email[]{}
 
\begin{abstract}
    Standard $3\times2$-point cosmological analyses utilize galaxy samples as direct tracers of the large-scale structure, which introduces significant theoretical challenges due to their complex connections with the underlying dark matter field. To mitigate these modeling uncertainties, we construct physics-informed priors on the linear galaxy bias ($b_1$) by coupling the {\tt\string UniverseMachine} empirical galaxy formation predictions with the {\tt\string Balrog} synthetic photometric injections to accurately capture clustering and selection effects. We apply this methodology to a $3\times2$-point forecast for a future Dark Energy Survey Year 6 (DES Y6) lens-equal-source analysis. This approach bypasses the traditional division of galaxies into separate foreground lens and background source populations, thus reducing systematic parameterizations. Implemented within the CoCoA framework, our forecasts show that the lens-equal-source paradigm with uninformative priors is already competitive with standard $3\times2$-point analyses. Crucially, incorporating our physics-informed $b_1$ priors significantly tightens cosmological constraints on $\Omega_{\rm m}$ and $\sigma_8$ in the $\Lambda$CDM model by $50\%-70\%$ in their 1$\sigma$ credible interval, as well as around $40\%$ improvement for $(w_0, w_a)$ in the $w_0w_a$CDM model. Furthermore, this framework naturally facilitates the self-calibration of photometric redshift uncertainties, driven primarily by galaxy-galaxy lensing and supplemented by galaxy clustering. By simultaneously compressing the systematic parameter space and shrinking the prior volume, this unified approach offers a scalable and robust framework for next-generation surveys.
\end{abstract}



\section{Introduction} 

Over the past decade, wide-field photometric surveys such as the Dark Energy Survey (DES) \citep{DES_whitepaper}, the Kilo-Degree Survey (KiDS) \citep{KIDS_whitepaper}, and the Hyper Suprime-Cam Subaru Strategic Program (HSC-SSP) \citep{HSC_whitepaper} have established the joint analysis of large-scale structure and weak gravitational lensing as a robust probe of the standard and beyond $\Lambda$CDM cosmological models. By combining the auto-correlation of foreground galaxy positions (galaxy clustering), the auto-correlation of background lensed galaxy shapes (cosmic shear), and their cross-correlation (galaxy-galaxy lensing), these so-called $3\times2$-point analyses \citep{kids1000-3x2pt, Krause2021, DESY3_3x2pt, HSCY3_3x2pt_bias_model, HSCY3_3x2pt_halo_model} effectively break parameter degeneracies to yield stringent constraints on the matter density parameter $\Omega_{\rm m}$ and the amplitude of structure $\sigma_8$, or their specific combination $S_8=\sigma_8\sqrt{\Omega_{\rm m}/0.3}$ which represents the primary axis of sensitivity for cosmic shear measurements \citep{HSCY1-cosmicshear, kids1000-3x2pt, HSCY3-cosmicshear, kidslegacy-cosmicshear, DESY6_3x2pt}. However, as statistical precision continues to grow in the current high-quality datasets like DES Year 6 (Y6) and next-generation surveys such as the Vera C. Rubin Observatory Legacy Survey of Space and Time (LSST) \citep{LSST_whitepaper} or the Nancy Grace Roman Space Telescope \citep{Spergel2015,Roman_cosmology}, the constraining power of these analyses is increasingly limited by systematic uncertainties, e.g.~photometric redshift (photo-$z$, see e.g.~\cite{Ma2006, Masters2015, Yin2025, Bernstein2026}) errors, shear calibration \citep{Sheldon2017, Giblin2021, Li2022, Sheldon2023, Yamamoto2025}, intrinsic alignment \citep{Troxel2015, Krause2016, Chisari2025, Fortuna2025} and uncertainties in modeling small scale physics (galaxy-halo connection, e.g.~\cite{Wechsler2018}) and baryonic feedback, e.g.~\cite{Chisari2019}).

A primary challenge in maximizing the cosmological information extracted from these surveys lies in the theoretical complexity of the halo-galaxy connection. Deep, flux-limited galaxy samples exhibit intricate relationships with their host dark matter halos. Its halo occupation distribution (HOD) \citep{Berlind2002, Zheng2005} exhibits non-trivial central incompleteness, the derived galaxy bias\footnote{For a detailed review of galaxy bias and large-scale structure, we recommend \cite{Desjacques2018}.} from HOD shows significant redshift evolution \citep{Salcedo2022, Contreras2023, Yuan2024, Salcedo2025}, and there are evidences that galaxy assembly bias also exists \citep{Wang2013, Obuljen2020, Yuan2021, Wang2022}. If analyzed with uninformative, wide priors on the linear galaxy bias ($b_1$), we have abandoned these complexities which can provide helpful information for the linear galaxy bias priors and can trigger parameter volume effects, slowing down Markov Chain Monte Carlo (MCMC) convergence and degrading the very cosmological constraints which $3\times2$-point analyses aim to improve. 

To overcome this limitation, the central focus of this work is the development and application of physics-informed, simulation-driven priors on the linear galaxy bias. Regarding the informed priors on galaxy biases, there are applications in previous works on galaxy clustering such as \cite{Ivanov2024} using the Effective Field Theory (EFT) parameters. Our approach is different as we do not assume beforehand a parametrized form of HOD and populate galaxies in N-body simulations with varying HOD parameters. Rather, we leverage physics-informed priors derived from high-fidelity mock catalogs, by coupling the empirical galaxy formation predictions of the {\tt\string UniverseMachine}\footnote{\url{https://www.peterbehroozi.com/data.html}}~\citep{Behroozi2019} with the rigorous synthetic photometric injections of {\tt\string Balrog}~\citep{Everett2022, Anbajagane2025}. This allows us to accurately model the clustering and selection effects of the DES Y6 source population without prior assumptions on our HOD. We then construct the HOD from these realistic mocks directly and propagate those constraints into a robust prior on the linear galaxy bias $b_1$, successfully bridging the gap between galaxy formation and cosmological inference with large-scale structure.

We apply this galaxy formation prior within the highly promising ``lens-equal-source" paradigm. Conventionally, $3\times2$-point analyses divide the observed galaxies into two distinct populations: a foreground ``lens" sample such as a high-fidelity, flux-limited selection of luminous red galaxies \citep{Rozo2016, Weaverdyck2026} (note that there are other equally valid choices) optimized for precise clustering and photo-$z$ measurements, and a background ``source" sample optimized for shape measurements \citep{Zuntz2018, Gatti2021, Yamamoto2025}. Because these two samples are distinct, their systematic uncertainties, especially the photo-$z$ uncertainty modeling, are parameterized independently. This decoupling expands the dimensionality of the likelihood parameter space, diluting the overall cosmological constraining power.

A highly promising alternative to this standard approach is to use the exact same galaxy sample for both lenses and sources \citep{Schaan2020, Fang2022, Boruah2023, Paganin2024, Johnston2025, Salcedo2025, Hamana2026}. This ``lens-equal-source" paradigm can effectively compress the systematic parameter space. Within this paradigm, the same photo-$z$ error modeling applies simultaneously to the clustering, cosmic shear, and galaxy-galaxy lensing signals. In addition, the cross-correlations of galaxy-galaxy lensing act as a powerful self-calibration mechanism on photo-z uncertainties which will be demonstrated and discussed in Section~\ref{subsec:LambdaCDM} and Appendix~\ref{appendix:photo-z_self_calibration}. 

The paper is organized as follows. In Section~\ref{sec:mocks_construction}, we detail the construction of our realistic mock DES Y6 source catalogs, highlighting the integration of {\tt\string UniverseMachine} simulations and {\tt\string Balrog} synthetic image injections. In Section~\ref{sec:hod_modeling}, we describe the extraction of the source HOD and outline the methodology for translating these HOD constraints, alongside sampled cosmological dependence, into an informed prior on the linear galaxy bias $b_1$. In Section~\ref{sec:likelihood_pipeline}, we integrate this informed physical prior into the {\tt\string CoCoA}\footnote{\url{https://github.com/CosmoLike/cocoa}} likelihood analysis pipeline \citep{cobaya, cosmolike, cocoa_code_comparison}. In Section~\ref{sec:results}, we present the forecast results, demonstrating the impact of both the lens-equal-source concept and the informed prior on cosmological and nuisance parameter constraints. Finally, we conclude and discuss plans for future applications to actual DES Y6 and next-generation survey data in Section~\ref{sec:conclusion}.

\section{Constructing Mocks of DES Y6 Source Galaxy Imaging} \label{sec:mocks_construction}
Here we adapt the method of \cite{Salcedo2025} to our analysis. Interested readers are referred to that work for a detailed description of the original approach.

\subsection{Source Galaxy Selection in DES Y6 Data} \label{subsec:y6_source_selection}
The DES Y6 {\tt\string METADETECTION} shape catalog \citep{Yamamoto2025} applies a two-stage pipeline of cell-based image coaddition and shear measurements with
{\tt\string METADETECTION} \citep{Sheldon2023, Yamamoto2025} to a series of data generated during the standard DES processing \citep{Morganson2018}, e.g.~the Single Epoch (SE) images, the {\tt\string Pixmappy} astrometry \citep{Plazas2014, Bernstein2017} among others. The resulting catalog spans 4422 $\rm deg^{2}$ of the southern sky, consisting of 151,922,791 galaxies with their shape measurement performed over \textit{riz}-band exposures.

Detected objects, after surviving the pixel and spatial-level masks, need to pass the object selection criteria before they enter the final source catalog \citep{Yamamoto2025}. We list them below as they will be implemented to select our mock source catalog later:
\begin{enumerate}
    \item $T^{\rm gauss}/T^{\rm gauss}_{\rm PSF} > 0.5$: Employing a star-galaxy separation using object size ratio ($T^{\rm gauss}/T^{\rm gauss}_{\rm PSF}$), which is a measure of how well an object is resolved.
    \item $S/N^{\rm gauss} > 10$: A standard {\tt\string METADETECTION} cut to avoid noisy shape measurements for low S/N detections and to reject low S/N stars that otherwise pass the $T^{\rm gauss}/T^{\rm gauss}_{\rm PSF} > 0.5$ cut.
    \item $T^{\rm gauss} < 20$ ${\rm arcsec}^2$: The large-size objects have a large fraction of them to be image artifacts or small galaxies whose measurement is impacted by the fluxes from nearby objects.
    \item Color and magnitude cuts are applied to limit objects to those with reliable photo-$z$s. These cuts are\footnote{While not used for shape measurement, the $g$-band is included in DES Y6 for photometric redshift estimation and data selection due to upgrades in color-dependent Point Spread Function (PSF) modeling \citep{Schutt2025}, unlike in the previous DES Year 3 (Y3) weak lensing shape catalog where \textit{g}-band was excluded from the analyses \citep{Gatti2021}.}:
    \begin{equation}
        g < 26.5 \ , r < 26.5 \ , i < 24.7 \ , z < 25.6 \ ,
    \end{equation}
    \begin{equation}
        |g-r| < 5 \ , |r-i|<5 \ , |i-z|<5 \ ,
    \end{equation}
    \item ${\tt\string mfrac} < 0.1$: This is the weighted masked fraction. Tests in image simulations suggested that utilizing ${\tt\string mfrac} < 0.1$ is sufficient not to introduce shear calibration biases.
    \item $T^{\rm pgauss} < 1.6 - 3.1 \times T^{\rm pgauss}_{\rm err}$: This removes a population of false detections that fall in a specific region of $(T^{\rm pgauss}, T^{\rm pgauss}_{\rm err})$ space. These detections typically occur around bright stars where the background subtraction leaves halos of stellar light in the image.
    \item $T^{\rm gauss} \times T^{\rm gauss}_{\rm err} < 1$ or $T^{\rm gauss} \times T^{\rm gauss}_{\rm err} > 10$: This cut was to avoid junk objects in cluster fields (i.e.~super-spreader objects).
\end{enumerate}

\subsection{UniverseMachine Galaxies} \label{subsec:universemachine}
The {\tt\string UniverseMachine} algorithm \citep{Behroozi2019} applies empirical models of galaxy formation to dark matter halo merger trees. It can determine individual galaxies' star formation rates (SFRs) as a function of the host haloes' potential well depths, redshifts, and assembly histories. With a total number of 44 free parameters \citep[see Table~2 in][]{Behroozi2019}, the model can generate a mock universe, which reflects the clustering statistics of the real Universe to build a likelihood function. An advanced MCMC algorithm \citep[a hybrid of adaptive Metropolis and stretch-step MCMC algorithms][]{Haario2001, Goodman2010} is utilized to sample the parameter space of the model that is consistent with observations, including  stellar mass functions (SMFs), SFRs, quenched fractions, UV luminosity functions. 

Through the following of this work, we use the public {\tt\string UniverseMachine} mock galaxy catalog, with the associated realistic specific star formation rates (sSFRs), SMFs, and host subhalo properties, built on the {\tt\string Bolshoi-Planck}\footnote{\url{https://www.cosmosim.org/metadata/bolshoi/}} dark matter simulation \citep{Klypin2016, Puebla2016}. The simulation follows a periodic, comoving volume of 250 Mpc/h on a side with $2048^3$ particles, enabling a high mass resolution ($1.6 \times 10^8$ $\rm M_{\sun}/\rm h$) which is sufficient to resolve the host halos for the majority of DES Y6 source galaxies. The adopted cosmology of the {\tt\string Bolshoi-Planck} simulation is consistent with Planck15 results \citep{Planck15}: flat $\Lambda$CDM, $h=0.678$, $\Omega_{\rm m}=0.307$, $\sigma_8=0.823$, $n_{\rm s}=0.96$. 

\subsection{Balrog Y6 Mock Catalog} \label{subsec:balrog_y6}

To extract a robust, physically motivated prior on the linear galaxy bias, our mock catalogs must reproduce the complex observational systematics and selection functions of the DES Y6 source data. To achieve this, we utilize the {\tt\string Balrog} pipeline \citep{Everett2022, Anbajagane2025}.

{\tt\string Balrog} is a software framework designed to precisely calibrate survey selection functions by injecting synthetic galaxy profiles directly into real survey SE images. Because the synthetic objects are embedded into the actual data, they naturally inherit the spatial variations in the point spread function (PSF) up to the sufficiently small error between the true PSF and the best-fit PSF model, background noise, bad pixel masking, and blending that characterize the limits of the real observations.

For the DES Y6 analysis, the {\tt\string Balrog} Y6 mock catalog  mimics the full DES Y6 footprint and observing conditions, processing the injected synthetic images through the exact same reduction and {\tt\string METADETECTION} measurement pipelines used for the real data. This allows us to map the complex, nonlinear transfer function between a galaxy's intrinsic, ``true" physical properties and its final, ``measured" properties in the Y6 shape catalog. Crucially, the Balrog Y6 mock catalog captures the exact pixel-level masking (such as {\tt\string mfrac} tracking in Section~\ref{subsec:y6_source_selection}) and spatial masking (e.g.,~bright star and foreground galaxy masks) applied to the real data, ensuring our mock completeness mirrors the actual survey.

The reason why {\tt\string Balrog} injection process relies on high-fidelity templates derived from the DES Deep Field \citep{Hartley2022} is because the Deep Field galaxies are observed to significantly greater depths than the main wide-field survey, they provide an effective sample of high signal-to-noise galaxy morphologies, fluxes, and robust photo-$z$s. Note that only a subset of DES Deep Field galaxies are injected into {\tt\string Balrog}, determined by a set of selection criteria\footnote{These selections only remove objects that have $<1\%$ probability of being detected, and therefore constitute a negligible fraction of the final catalog.} motivated by \cite{Everett2022} and implemented in \cite{Anbajagane2025}.

During the {\tt\string Balrog} run, each Deep Field injection is sampled hundreds of times, convolved with the local Y6 wide-field PSF, and added to the wide-field SE image pixels. Therefore, the output mock catalog implicitly contains the mapping from truth galaxy parameters to the recovered {\tt\string METADETECTION} measurements. These simulated measurements are the bases to which we later on apply the wide-field selection criteria in Section~\ref{subsec:y6_source_selection}, and create a mock catalog that reflects the highly non-trivial detection and selection biases of the DES Y6 source sample. We also note that we regenerated the {\tt\string Balrog} catalog for this work, as the publicly available release already has selection criteria applied, rendering it unsuitable for our analysis.

\subsection{COSMOS/UltraVISTA and DES Deep Fields Galaxy Catalog} \label{subsec:uvista_des_deep_field}
We use the public $\rm K_s$-selected {\tt\string UltraVISTA}\footnote{\url{https://local.strw.leidenuniv.nl/galaxyevolution/ULTRAVISTA/}} \citep{Muzzin2013} galaxy catalog to perform the galaxy matching with the {\tt\string UniverseMachine} mock catalog on one end. Furthermore, as the DES Deep Fields\footnote{\url{https://des.ncsa.illinois.edu/releases/y3a2/Y3deepfields}} \citep{Hartley2022} galaxy catalog overlaps with {\tt\string UltraVISTA} in the COSMOS field\footnote{\url{https://cosmos.astro.caltech.edu}} \citep{Scoville2007}, we can utilize this connection and link the matched galaxies to the corresponding synthetic photometric and size data from {\tt\string Balrog}. We will discuss more details of the process in later sections. 

{\tt\string UltraVISTA} galaxy catalog covers a total area of 1.62 $\rm deg^2$ of the COSMOS field, and has photometry in 30 bands including imaging of the Galaxy Evolution Explorer (GALEX) \citep{Martin2005}, Canada-France-Hawaii Telescope (CFHT)/Subaru \citep{Capak2007}, UltraVISTA \citep{McCracken2012}, and Spitzer \citep{Sanders2007}. The catalog covers a wide range of wavelength (0.15 $\mu\rm m$ - 24 $\mu\rm m$) for a total of 262,615 galaxies, after removing all objects with magnitudes $<3\sigma$ limit in the $\rm K_s$-band ($\rm K_s = 24.35$). 

The photo-$z$s of the {\tt\string UltraVISTA} galaxies are calculated using the {\tt\string EAZY} code \citep{Brammer2008}, reaching an excellent agreement with the overlapping spectroscopic redshifts from the literature such as zCOSMOS \citep{Lilly2009}. Rest-frame colors for galaxies have also been calculated with {\tt\string EAZY}. The UVJ color space in {\tt\string UltraVISTA} shows evidence of the galaxy bimodality up to $z\sim 2$. We will show later that this feature can be used to perform quiescent/star-forming separation. Stellar masses in the catalog are determined from fitting the spectral energy distributions (SEDs) of the galaxies to models such as \cite{Bruzual2003} and \cite{Maraston2005}. We adopt the results from \cite{Maraston2005} in our analyses following \cite{Salcedo2025}.

The DES Deep Fields comprise the set of fields where the integrated exposure time per pixel in the four key DECam passbands ($griz$) is approximately ten times that of the main DES survey area or greater \citep{Hartley2022}. In this work, we use galaxies in the COSMOS field that can also be identified in {\tt\string UltraVISTA} by cross-matching right ascension (RA) and Declination (Dec) between the two catalogs. The angular separation threshold is set to be $1^{\prime\prime}$. With this, we manage to identify $91\%$ of {\tt\string UltraVISTA} galaxies in DES Deep Field, with $1.2\%$ of the members multi-matched. 

DES Deep Field galaxies are taken as the input catalog into the {\tt\string Balrog} synthetic source injection (SSI) pipeline for Y6 analyses \citep{Anbajagane2025}, where the input comprises the fits to the  light profiles of objects. Each injected deep field galaxy possesses hundreds of synthetic photometric data realizations (including those quantities quoted in Section~\ref{subsec:y6_source_selection}) in the output {\tt\string Balrog} Y6 catalog. All these realizations share the same \texttt{ID} label in the {\tt\string Balrog} catalog which is inherited from the corresponding input galaxy in the Deep Field. 

Through the above described position matching and \texttt{ID} link, we can connect galaxies in {\tt\string UltraVISTA}, DES Deep Field, and {\tt\string Balrog} Y6 catalogs.

\subsection{Matching UniverseMachine and COSMOS/UltraVISTA galaxies}
\label{subsec:UM_UVISTA_Balrog_match}
\begin{figure}[ht!]
    \centering
    \includegraphics[width=\linewidth]{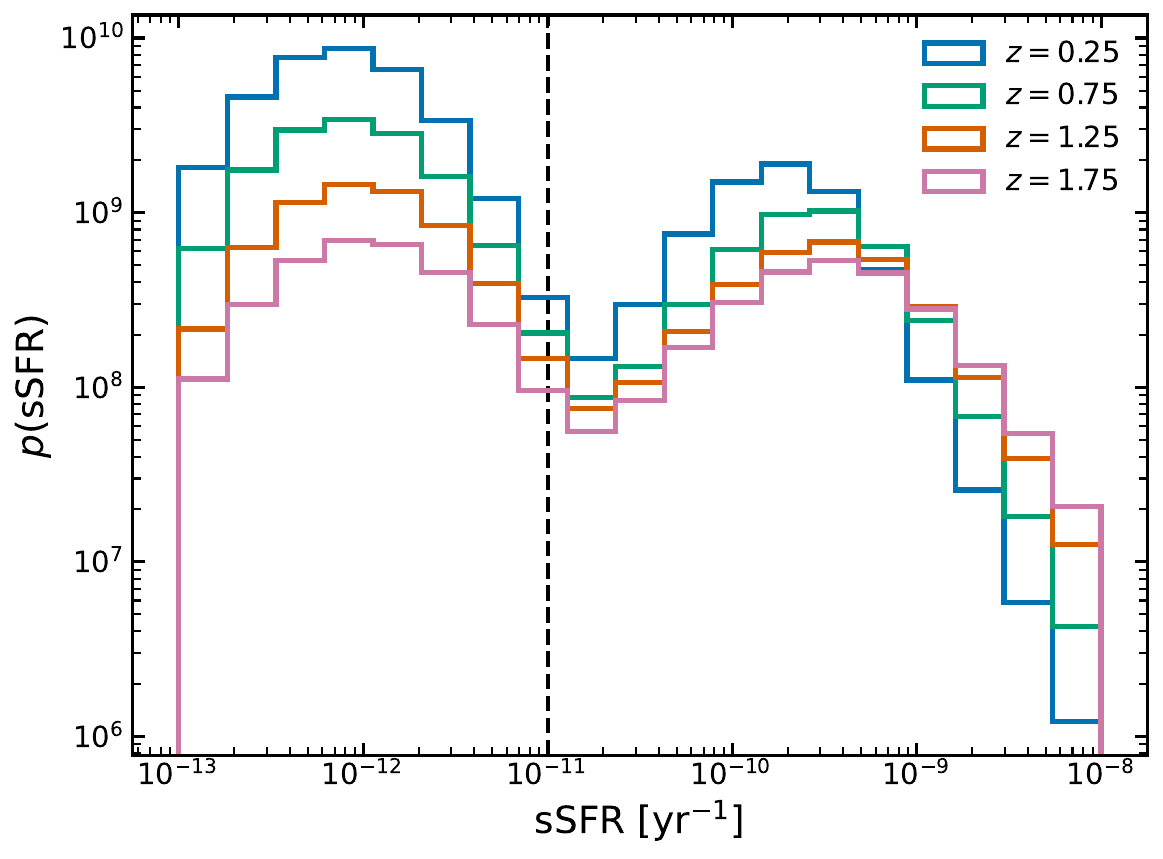}
    \caption{Probability density distribution of the {\tt\string UniverseMachine} fiducial simulation sSFR across 4 $z$ values. The vertical dashed line marks ${\rm sSFR} = 10^{-11}$ ${\rm yr}^{-1}$. It is located at a local minimum of the distributions and split the galaxy population into star-forming and quiescent groups.}
    \label{fig:UM_ssfr}
\end{figure}

To obtain insight into the form of the DES source galaxy HOD, we match {\tt\string UltraVISTA} to {\tt\string UniverseMachine} galaxies, prepare it for the assignment of photometry and size from the {\tt\string Balrog} Y6 catalog. In the cases of both {\tt\string UltraVISTA} and {\tt\string UniverseMachine}, we rely on splitting galaxies into star-forming and quiescent populations. For {\tt\string UniverseMachine}, the split is performed based on the specific star formation rate (sSFR)\footnote{A galaxy’s SFR divided by its total stellar mass}. The threshold is ${\rm sSFR} = 10^{-11}$ ${\rm yr}^{-1}$, above which classified as star-forming, otherwise quiescent. We show such distributions of the fiducial {\tt\string UniverseMachine} galaxies in Figure~\ref{fig:UM_ssfr}. We observe that this threshold is insensitive to redshift.

\begin{figure}[ht!]
    \centering
    \includegraphics[width=\linewidth]{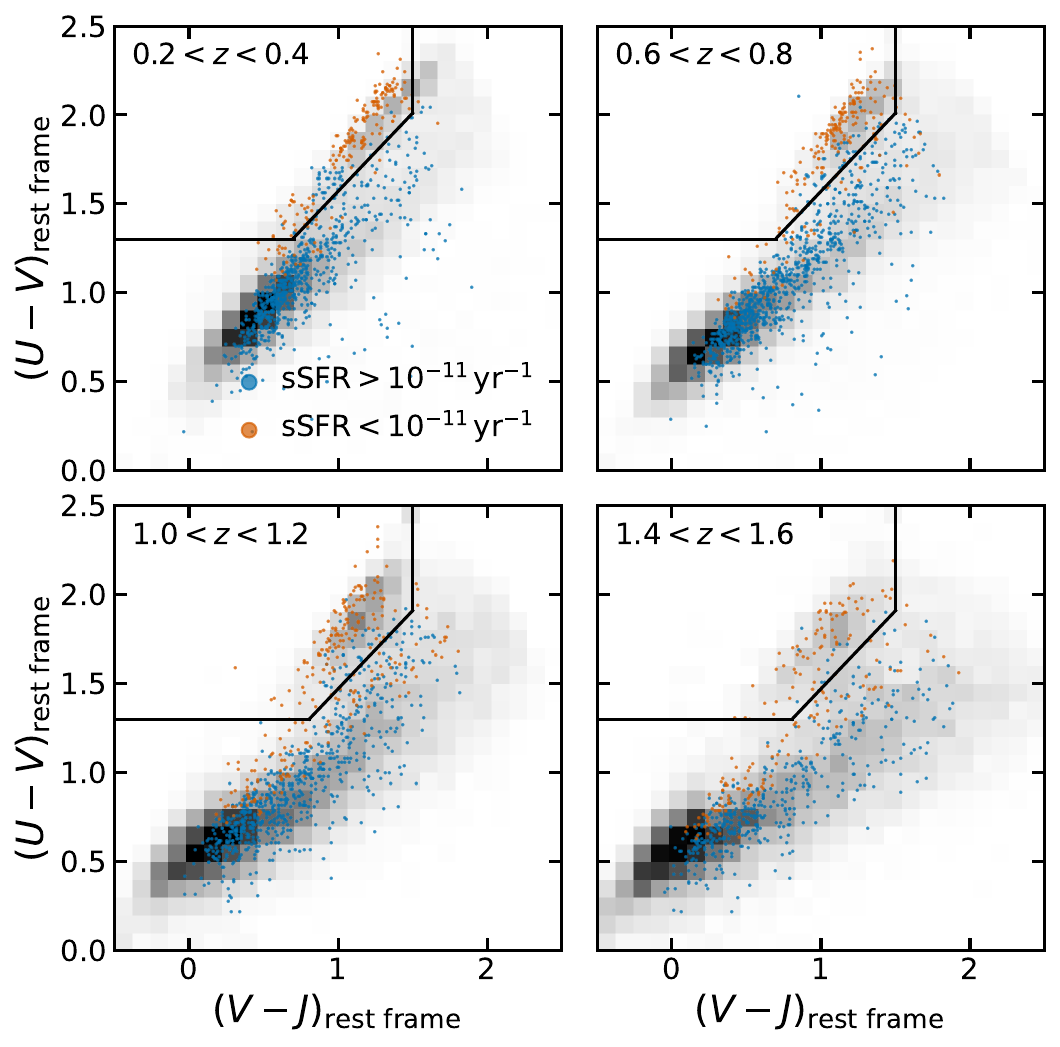}
    \caption{Color–color diagrams for {\tt\string UltraVISTA} galaxies binned by redshift. The black lines divide the the galaxies into quiescent (upper region) and star-forming (lower region) populations. A subsample of the galaxies are plotted as colored points: orange (quiescent, ${\rm sSFR} < 10^{-11}$ ${\rm yr}^{-1}$) or blue (star-forming, ${\rm sSFR} > 10^{-11}$ ${\rm yr}^{-1}$), based on the estimated sSFR of {\tt\string UltraVISTA}. We observe agreement between the quiescent/star-forming separation using color information and estimated sSFR.}
    \label{fig:UVISTA_color-color}
\end{figure}

For the {\tt\string UltraVISTA} galaxies, we use the bimodality in color–color (rest frame $U-V$ versus $V-J$) space to differentiate between star-forming and quiescent galaxies. As shown in Figure~\ref{fig:UVISTA_color-color}, there is a distinguishable segregation of {\tt\string UltraVISTA} galaxies in the $U-V$ versus $V-J$ space across four redshift slices. 
On top of that, we plot the subsample of star-forming (blue) and quiescent (orange) galaxies following the sSFR calculated by \cite{Muzzin2013}. For all redshift slices, the two populations divided based on the sSFR overlap well with the two segregation in the color-color diagram, thus confirming the feasibility of applying color-color cuts to separate star-forming galaxies from quiescent ones. We adopt the below cuts for the quiescent galaxies which are initially defined in \cite{Williams2009}, and later on modified in \cite{Muzzin2013, Muzzin2013_2}:
\begin{equation}
    \label{eq:color_cut1}
    U-V>1.3 \ {\rm and} \ V-J<1.5, \ {\rm for \ all} \ z \ , 
\end{equation}
\begin{equation}
    \label{eq:color_cut2}
    U-V>0.88(V-J)+0.69, \ {\rm for} \ 0.0<z<1.0 \ ,
\end{equation}
\begin{equation}
    \label{eq:color_cut3}
    U-V>0.88(V-J)+0.59, \ {\rm for} \ 1.0<z<3.0 \ ,
\end{equation}
whereas the complementary part in the color space composes of the star-forming galaxies. We plot the above color cuts as black lines in Figure~\ref{fig:UVISTA_color-color}. 

To match the {\tt\string UltraVISTA} to a redshift snapshot of the {\tt\string UniverseMachine} galaxies and assign {\tt\string Balrog} synthetic photometry and size data, we use the following procedure:
\begin{enumerate}
    \item We use 20 snapshots evenly spaced between $z=0$ and $2$ from the {\tt\string UniverseMachine} simulation. We select {\tt\string UltraVISTA} galaxies in the range $z_{\rm UM} - 0.05 < z_{\rm phot} < z_{\rm UM} + 0.05$, where $z_{\rm UM}$ is the redshift of the relevant {\tt\string UniverseMachine} snapshot and $z_{\rm phot}$ is the photometrically estimated redshift for each {\tt\string UltraVISTA} galaxy. As pointed out in \cite{Salcedo2025}, this binning is coarse relative to the photo-$z$ uncertainty of {\tt\string UltraVISTA} galaxies and help to mitigate the impact of photo-$z$ uncertainties of those galaxies. They also showed that  the resulting HODs do not evolve significantly within a redshift interval comparable to the photo-$z$ uncertainty.
    \item Separate {\tt\string UniverseMachine} and {\tt\string UltraVISTA} galaxies within the same redshift bin into quiescent and star-forming populations, as described above. In the former case, this is done directly with the sSFR. In the latter case, this separation is determined in the rest frame color space.
    \item For each {\tt\string UniverseMachine} galaxy, we match the {\tt\string UltraVISTA} galaxy that is closest in stellar mass and of the same population (quiescent/star-forming).
    \item Based on the matched {\tt\string UltraVISTA} galaxies, we can identify the corresponding DES Deep Field galaxy {\tt\string ID} through the sky-position cross-match as discussed in Section~\ref{subsec:uvista_des_deep_field}, and assign such an {\tt\string ID} to each {\tt\string UniverseMachine} galaxy.
    \item Finally, if the {\tt\string ID} passes the {\tt\string Balrog} Y6 pre-selection mentioned in Section~\ref{subsec:balrog_y6}, we retrieve all corresponding synthetic photometry and size data from the {\tt\string Balrog} catalog. We then randomly select one realization from this matched set and assign its properties to the respective {\tt\string UniverseMachine} galaxy.
\end{enumerate}

Through this procedure, we generate a mock galaxy catalog where each galaxy is assigned synthetic photometry and size measurements that reflect the characteristics of the DES Y6 {\tt\string METADETECTION} pipeline. We then apply the DES Y6 source selection criteria to our mock galaxies. These criteria, detailed in Section~\ref{subsec:y6_source_selection}, are summarized as follows:
\begin{equation}
    \label{eq:source_selection1}
    T^{\rm gauss}/T^{\rm gauss}_{\rm PSF} > 0.5 \ ,
\end{equation}
\begin{equation}
    \label{eq:source_selection2}
    S/N^{\rm gauss} > 10 \ ,
\end{equation}
\begin{equation}
    \label{eq:source_selection3}
    T^{\rm gauss} < 20 \ ,
\end{equation}
\begin{equation}
    \label{eq:source_selection4}
    g < 26.5 \ , r < 26.5 \ , i < 24.7 \ , z < 25.6 \ ,
\end{equation}
\begin{equation}
    \label{eq:source_selection5}
    |g-r| < 5 \ , |r-i|<5 \ , |i-z|<5 \ ,
\end{equation}
\begin{equation}
    \label{eq:source_selection6}
    {\tt\string mfrac} < 0.1 \ ,
\end{equation}
\begin{equation}
    \label{eq:source_selection7}
    T^{\rm pgauss} < 1.6 - 3.1 \times T^{\rm pgauss}_{\rm err} \ ,
\end{equation}
\begin{equation}
    \label{eq:source_selection8}
    T^{\rm gauss} \times T^{\rm gauss}_{\rm err} < 1 \ {\rm or} \ T^{\rm gauss} \times T^{\rm gauss}_{\rm err} > 10 \ .
\end{equation}
Applying these cuts yields a final galaxy catalog that serves as our mock DES Y6 source sample.

\section{Constructing Linear Galaxy Bias Priors for DES Y6 Source Galaxies} \label{sec:hod_modeling}
After obtaining the mock DES Y6 source sample, we proceed to build the linear galaxy bias $b_1^i$ ($i=1,\ldots,4$) prior for the four source tomographic bins in the DES Y6 analysis. 

We adopt the below process to dynamically calculate the $b_1^i$ ($i=1,\ldots,4$) values at every sampling step in the Monte Carlo Markov Chain (MCMC):
\begin{enumerate}
    \item We directly measure the HOD from the ensemble containing 2500 mock source samples, each of them across all 20 redshifts mentioned in Section~\ref{subsec:UM_UVISTA_Balrog_match} (see in Section~\ref{subsec:UM_model_uncertainty} how to generate this ensemble by considering the {\tt\string UniverseMachine} model uncertainties). Combining with the halo catalog at the same redshift, we can identify the central and satellite galaxies in the corresponding host and sub-halos. We then create logarithmic mass bins across the range of host halo virial masses, and calculate the mean number of central galaxies $\langle N_{\rm cen}\rangle$, the mean number of satellite galaxies $\langle N_{\rm sat}\rangle$, and the mean total galaxies $\langle N_{\rm tot}\rangle$ from all host halos that fall into each specific mass bin. To account for variations in the background cosmology during the likelihood analysis, we parameterize these measured HODs as a function of the scaled halo mass $M_h/M_c(z)$, where $M_c(z)$ is the characteristic collapse mass satisfying $\sigma(M_c(z), z) = \delta_c$ ($\sigma(M,z)$ is the square root of the variance in the linear density field, and $\delta_c = 1.686$ is the threshold linear overdensity for spherical collapse). We then apply a Principal Component Analysis (PCA) representation of the Halo Occupation Distribution (HOD) uncertainties to this ensemble as discussed in Appendix.~\ref{appendix:pca_for_hod}. This PCA representation of the HOD would later on be combined with cosmological and photo-$z$ parameters sampled during the likelihood analysis.
    \item Once the total galaxy HOD, now expressed as $\langle N_{\rm tot}\vert{}M_h/M_c(z)\rangle$, is obtained, we can calculate the 3D linear galaxy bias $b_g(z)$ as \citep{Zheng2007, Kazuyuki2024}
    \begin{equation}
        \label{eq:b1_equation_1}
        b_g(z) = \frac{1}{\bar{n}_g}\int {\rm d}M_h \frac{{\rm d}n}{{\rm d}M_h}b_h(M_h)\langle N_{\rm tot}|M_h / M_c(z)\rangle \ ,
    \end{equation}
    where $M_h$ is the host halo virial mass, $\bar{n}_g$ is the mean number density of galaxies, $\frac{{\rm d}n}{{\rm d}M_h}$ is the halo mass function, $b_h(M_h)$ is the linear halo bias. For the halo mass function and halo bias, we use the fitting functions from \cite{Tinker2008} and \cite{Tinker2010} implemented in {\tt\string Colossus}\footnote{\url{https://bdiemer.bitbucket.io/colossus/index.html}} \citep{Diemer2018}, respectively.
    \item With $b_g(z)$ calculated as a function of redshift, we can project it along the line-of-sight (LOS), weighted by the DES Y6 source redshift distributions
    \begin{equation}
        \label{eq:bg_projection}
        b_1^i = \int {\rm d}z   \ n^i(z) b_g(z) \ , \ i=1,\ldots,4 \ ,
    \end{equation}
    where $b_1^i$ is the linear galaxy bias of the $i$th tomographic bin, and $n^i(z)$ is the source redshift distribution of the $i$th tomographic bin.
\end{enumerate}

Besides the above calculation process, we implement the assembly bias correction on $b_g$ following Eq.\eqref{eq:b1_equation_1}. Details are included in Appendix~\ref{appendix:assembly_bias}. All the linear galaxy bias results presented below incorporate this correction without further explicit statements. 

\begin{figure}
    \centering
    \includegraphics[width=\linewidth]{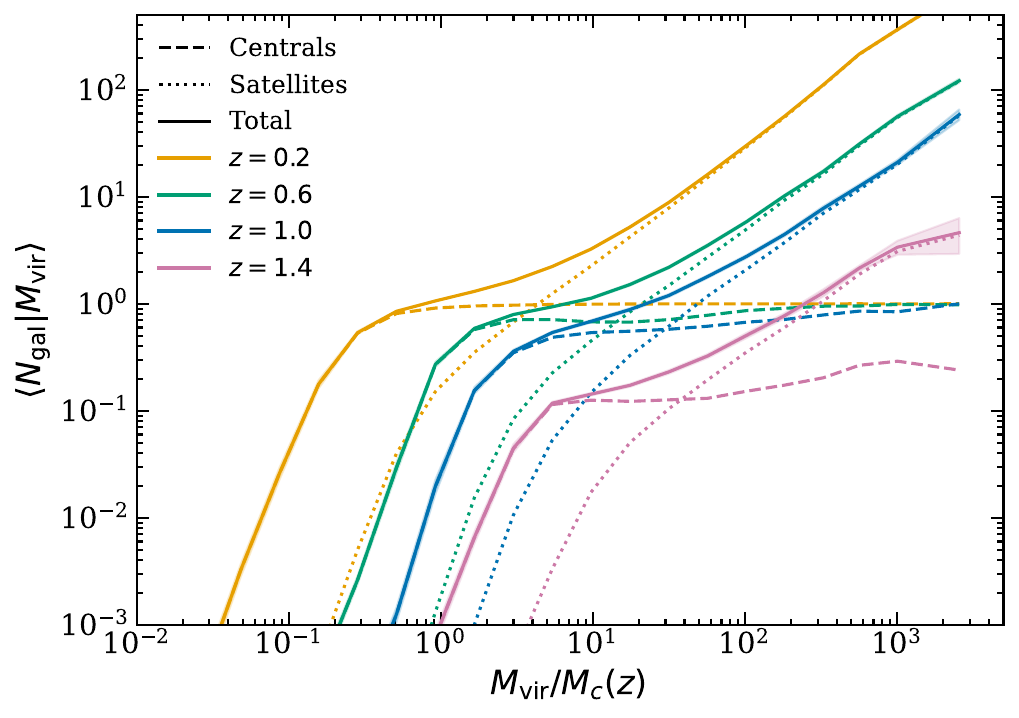}
    \caption{The HOD of matched source galaxies (described in Section~\ref{subsec:UM_UVISTA_Balrog_match}) for central (dashed), satellite (dotted), and all (solid) galaxies. It shows how the source HOD varies with redshift. We observe significant redshift evolution when moving from $z=0$ to $z=2$, particularly in the characteristic mass scales for hosting centrals and satellites. All curves shown here are the mean of the 2500 HOD realizations, which will be explained with details in Section~\ref{subsec:UM_model_uncertainty}. The shaded bands on total galaxy HODs denote the standard deviation of these 2500 realizations.}
    \label{fig:measured_hod}
\end{figure}

In Figure~\ref{fig:measured_hod}, we show our measured source HOD over a range of redshifts for centrals, satellites and total galaxies. We plot the mass dependence of the HOD in terms of the characteristic collapse mass $M_c(z)$. Across redshifts, we see that the central occupation is roughly consistent with the standard form, i.e.~an error function, despite the significant incompleteness.

We observe that this central occupation does not converge to a single value at high masses. Furthermore, the specific level of this central incompleteness is heavily dependent on redshift. In the case of the satellites, the occupation at all redshifts takes the familiar form of a power law combined with an exponential cutoff at low masses. While the slope of the satellite occupation power law evolves only negligibly with redshift, both the cutoff mass and the characteristic mass required to host a satellite show clear redshift dependence. For a detailed discussion on how the source selection criteria impact the resulting HOD, we refer the reader to \cite{Salcedo2025}. Here, we present only the results obtained after applying the full selection criteria detailed in Section~\ref{subsec:y6_source_selection}. As a side remark, population-level forward-modeling and stellar population synthesis (SPS) frameworks such as {\tt\string pop-cosmos} \citep{Alsing2024, Thorp2025, Halder2026} and {\tt\string GalSBI-SPS} \citep{Fischbacher2025, Tortorelli2025, Frediani2026} also offer a promising route to constructing informed priors on $b_1$. By coupling large mock galaxy populations generated from these frameworks with N-body simulations and a galaxy--halo connection model, one can directly forward-model realistic survey selection cuts to predict galaxy bias. We note this as a promising avenue for future investigation.

\subsection{SMF and sSFR uncertainties in the UniverseMachine model}
\label{subsec:UM_model_uncertainty}
As introduced in Section~\ref{subsec:universemachine}, the {\tt\string UniverseMachine} algorithm models the galaxy formation history within a 44-dimensional parameter space. To account for the associated modeling uncertainties in the most rigorous sense, we should adequately draw samples from the posterior distribution of these 44 parameters, obtained from likelihood analysis calibrated with real observational data. For each sampled point, we generate a corresponding {\tt\string UniverseMachine} mock catalog and apply the photometry and size matching as well as HOD measurement procedures detailed in Sections~\ref{subsec:UM_UVISTA_Balrog_match} and~\ref{sec:hod_modeling}. The variance across these derived HOD realizations captures the underlying algorithmic uncertainty, which we then propagate to the tomographic linear galaxy bias parameters, $b_1^i$ ($i=1,\ldots,4$).

However, running the {\tt\string UniverseMachine} algorithm hundreds or even thousands of times, with each realization spanning the source redshift range, is numerically expensive. As discussed in \cite{Salcedo2025}, the two most critical statistics on which our matching scheme relies are the SMF and sSFR. Therefore, as an alternative, we utilize the uncertainties of the SMF and sSFR across the model posterior distribution provided in the data products on the {\tt\string Bolshoi-Planck} simulation. 

\begin{figure}[ht!]
    \centering
    \includegraphics[width=\linewidth]{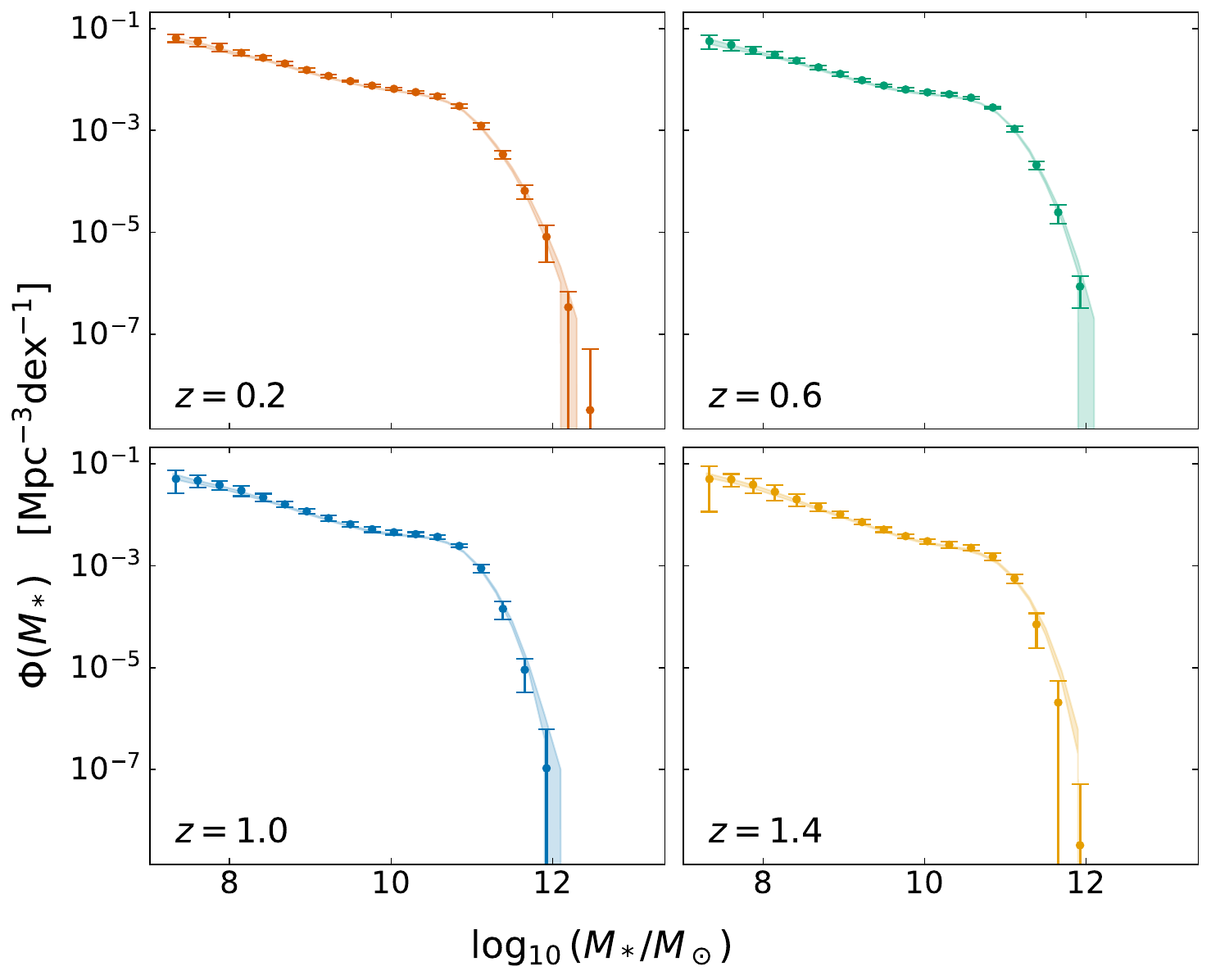}
    \caption{The stellar mass function (SMF) in the {\tt\string UniverseMachine} simulation across a range of redshifts. The shaded regions represent the intrinsic modeling uncertainties in the {\tt\string UniverseMachine} algorithm propagated to the SMF. The data points are the mean values from the sampled 2500 mock realizations, the error bars denote the $3\sigma$ span of those 2500 realizations.}
    \label{fig:smf}
\end{figure}

\begin{figure}[ht!]
    \centering
    \includegraphics[width=\linewidth]{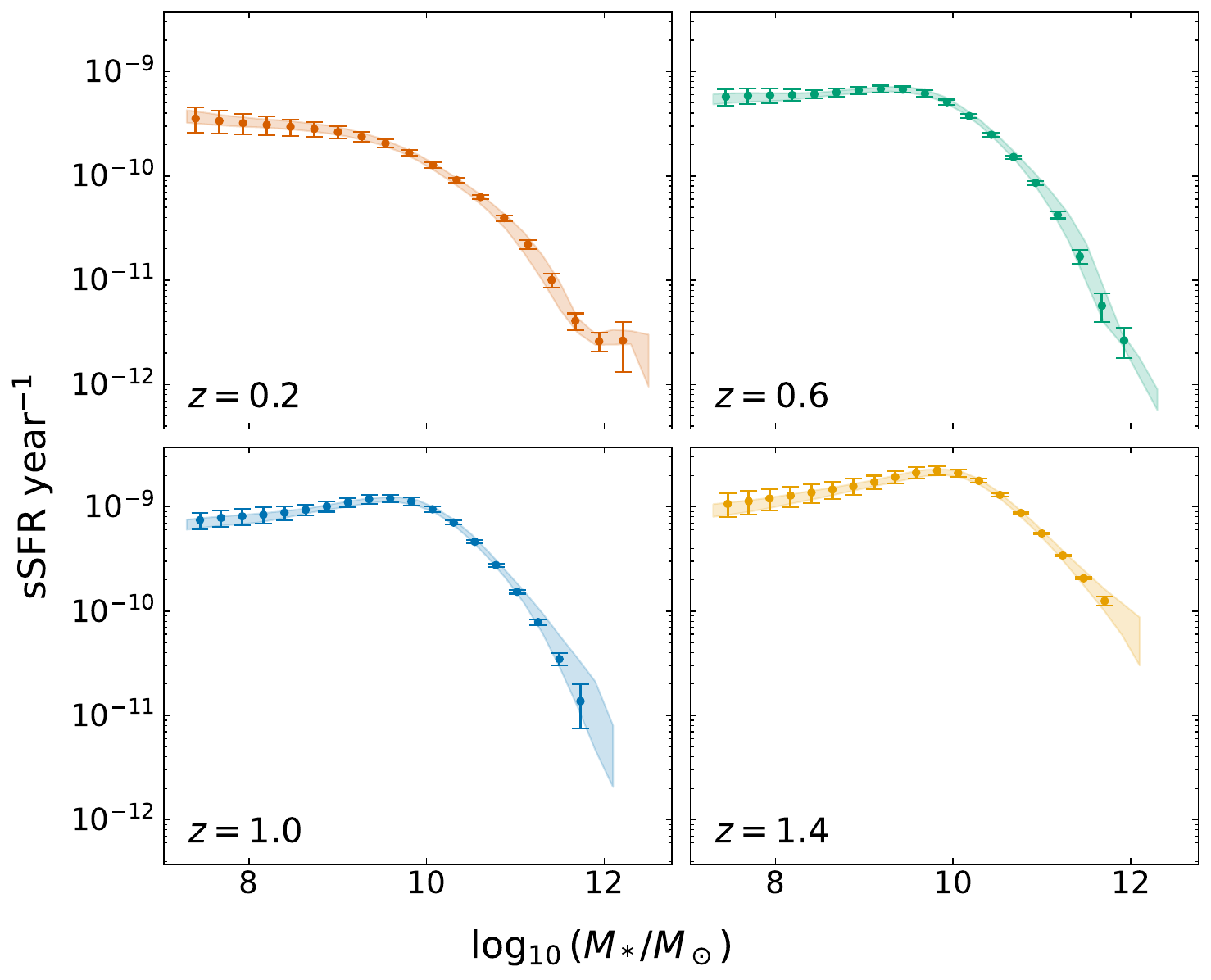}
    \caption{The specific stellar formation rate (sSFR) in the {\tt\string UniverseMachine} simulation across a range of redshifts. The shaded regions represent the intrinsic modeling uncertainties in the {\tt\string UniverseMachine} algorithm propagated to the sSFR. The data points are the mean values from the sampled 2500 mock realizations, the error bars denote the $3\sigma$ span of those 2500 realizations.}
    \label{fig:ssfr}
\end{figure}

To construct new realizations of the {\tt\string UniverseMachine} mock galaxy catalog that properly capture the above uncertainties, we implement a rank-order abundance matching technique based on Cumulative Distribution Function (CDF) mapping. For a given realization, we first sample a new target SMF from the existing error distribution. We then compute the cumulative number density, $n(>M_*)$, for both the fiducial {\tt\string UniverseMachine} catalog and the newly drawn target SMF. By preserving each simulated galaxy's original rank-ordering, and thus its fundamental connection to the underlying dark matter halo assembly history, we map the fiducial stellar masses to new values that strictly reproduce the target CDF. To self-consistently update the sSFR for each galaxy, we apply an analogous rank-order mapping procedure at fixed stellar mass bins. This ensures that the newly assigned sSFRs accurately reflect the perturbed distributions while preserving the intrinsic $M_*$--sSFR correlations and assembly bias features produced by the {\tt\string UniverseMachine} empirical model. We produce in total 2500 mock realizations and show the resulting span of SMF and sSFR in Figure~\ref{fig:smf} and \ref{fig:ssfr} respectively, where we show our ensemble of mocks reflect the modeling uncertainties from the {\tt\string UniverseMachine} algorithm. In \cite{Salcedo2025}, they drew 100 realizations from the {\tt\string UniverseMachine} posterior and computed the expected source HOD for each. Propagating these realizations through the matching scheme, they found that the resulting HOD uncertainty is at the $3\% - 5\%$ level\footnote{We do not use these realizations because their limited redshift range ($z \approx 0.25 - 1.2$) is insufficient to cover the full DES Y6 source redshift distribution, particularly in the first and fourth tomographic bins (see Figure~\ref{fig:nz_uncertainty}).}. This is consistent with our HOD uncertainty shown in Figure~\ref{fig:measured_hod}, propagated from the SMF and sSFR uncertainties as described above, which ranges from $1\%$ to $6\%$ depending on redshift and halo mass.

\begin{figure}[ht!]
    \centering
    \includegraphics[width=\linewidth]{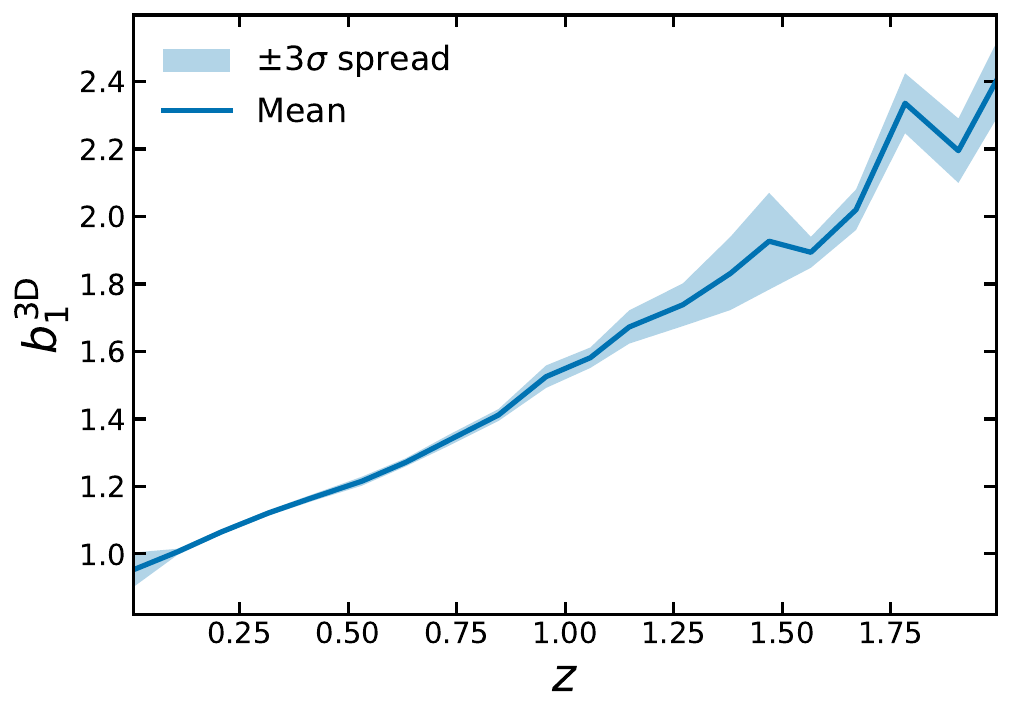}
    \caption{Redshift evolution of the 3D linear galaxy bias at the fiducial {\tt\string Bolshoi-Planck} cosmology with $3\sigma$ uncertainty interval. The mean curve connects 20 data points evenly spaced between $z=0$ and $z=2.0$.}
    \label{fig:b1_3D_z}
\end{figure}

In Figure~\ref{fig:b1_3D_z}, we show the 3D linear galaxy bias calculated by Eq.\eqref{eq:b1_equation_1} at the fiducial cosmology of the {\tt\string Bolshoi-Planck} simulation. 
The uncertainties propagated from the above 2500 mock realizations with different SMFs and sSFRs are represented by the blue shaded band in Figure~\ref{fig:b1_3D_z} at $3\sigma$ level\footnote{This uncertainty level also includes the survey-specific observational systematics, as each of the 2500 {\tt\string UniverseMachine} mock catalogs goes through the matching scheme in Section~\ref{subsec:UM_UVISTA_Balrog_match}}. We observe that those uncertainties increase as moving towards the end of $z=2$. This occurs because, at high redshifts, survey selection effects admit less number of galaxies into the final DES Y6 mock source catalog, leading to an intrinsically larger scattering in the HOD measurement (see Figure~\ref{fig:measured_hod}). Besides, the selection effects also preferentially retain galaxies with higher stellar masses which are more luminous at high redshifts. Those galaxies at the high stellar mass end of the SMF and sSFR possess larger scattering in the {\tt\string UniverseMachine} data products.

\subsection{Cosmology and photo-$z$ uncertainty parameters sampling}
\label{subsec:cosmology_dependence}
As discussed at the begining of Section~\ref{sec:hod_modeling}, in this work, we assume that a cosmology dependence of our source HOD through its scaled mass $M_h/M_c(z)$. For a detailed discussion of this assumption, we refer the reader to Appendix~\ref{appendix:hod_cosmo_dependence}. Under this assumption, the cosmological dependence of the tomographic linear galaxy biases enters our modeling through three channels in Eq.\eqref{eq:b1_equation_1}: the halo mass function, the linear halo bias, and the scaling of the HOD mass via the characteristic collapse mass $M_c(z)$.

During the likelihood analysis, we sample cosmological parameter vectors, spanning $\Omega_{\rm m}$, $10^9 A_s$, $h$, $\Omega_{\rm b}$, $n_{\rm s}$, plus $w_0$ and $w_a$ (Section~\ref{subsec:w0wacdm}), drawn from the baseline DES Y6 prior distribution (see \cite{DESY6_3x2pt} or Table~\ref{tab:priors}). For each sampled cosmology, we compute the corresponding halo mass function and linear halo bias. We then combine these quantities with a PCA reconstructed HOD via the sampled principal component amplitude coefficients to derive the 3D linear galaxy bias as shown in Eq.\eqref{eq:b1_equation_1}.

\begin{figure}[ht!]
    \centering
    \includegraphics[width=0.9\linewidth]{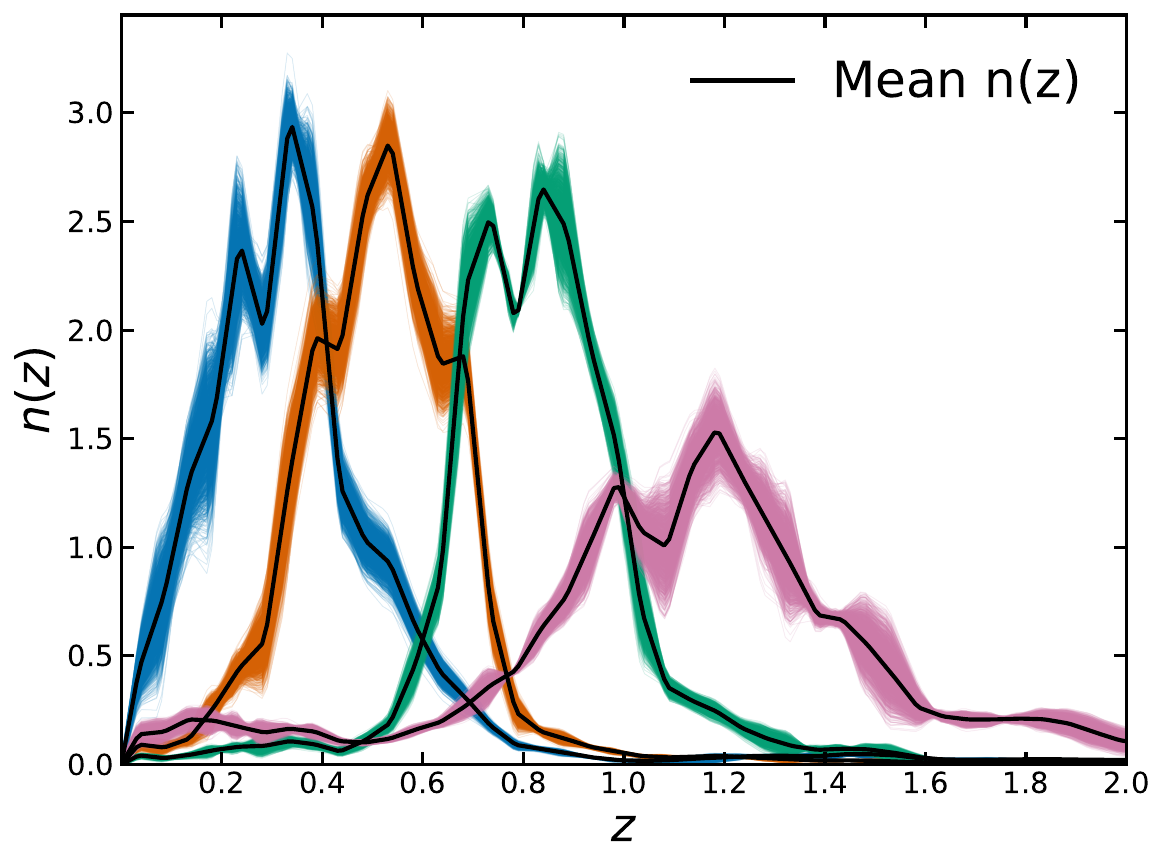}
    \caption{Redshift distributions for the four DES Y6 source tomographic bins across the range $0 < z < 2$. The solid black lines indicate the mean distributions for each bin. The colored bands represent 2500 $n^i(z)$ ($i = 1, \dots, 4$) realizations, generated by sampling from the mode amplitude parameter priors established in the DES Y6 analysis \citep{Bernstein2026, DESY6_3x2pt}.}
    \label{fig:nz_uncertainty}
\end{figure}

In the DES Y6 analysis, uncertainties in the source redshift distributions $n^i(z)$ (Eq.\eqref{eq:bg_projection}) are modeled using a mode projection approach \citep{Bernstein2026}. Figure~\ref{fig:nz_uncertainty} illustrates this method by presenting the mean $n^i(z)$ distributions for the four source tomographic bins ($i = 1, \dots, 4$) alongside 2500 realizations generated by sampling from the seven shared mode amplitude priors established by \cite{DESY6_3x2pt}. Note that this visualization serves as a demonstration of the mode projection technique, our primary forecast results retain the mean-shift parameterization to model photo-$z$ uncertainties, consistent with the implementation in \cite{DESY3_3x2pt}. The implementation of the mode projection approach will be considered in our future works.

To summarize, in our likelihood analysis, the five PCA amplitude coefficients $c_k$ are treated as freely sampled parameters (see Appendix.~\ref{appendix:pca_for_hod} for the justification why we select five principal components to represent the HOD ensemble). At every sampling step, the pipeline reconstructs the HOD using these $c_k$ values, updates the halo mass function and linear halo bias based on the current cosmological parameters, and updates $n^i(z)$ based on the sampled photo-z parameters. These dynamically generated inputs are then integrated to produce the exact $b_1^i$ ($i=1,\ldots,4$) values for that specific MCMC step, propagating all structural and observational uncertainties directly into the likelihood without specifying any prior ranges on $b_1^i$ ($i=1,\ldots,4$) beforehand.

\section{Likelihood Analyses with {\tt\string CoCoA} framework} \label{sec:likelihood_pipeline}

We use \texttt{CoCoA}, the \texttt{Cobaya}-\texttt{Cosmolike} Architecture~\citep{cobaya, cosmolike, cocoa_code_comparison}, to simulate the 2-point auto- and cross-correlation functions of galaxy shapes and positions in the lens-equals-sources setup. We use \texttt{CosmoCov}~\citep{cosmocov}, an extension of \texttt{Cosmolike}, to generate analytical covariance matrices. In the following, we describe the details of the data vector and covariance matrix generation, the modelling of the correlation functions, and the Bayesian data analysis techniques used to forecast the cosmological parameter constraints.

We use the tomographic redshift distribution of the DES Y6 {\tt\string METADETECTION} galaxy catalog described in Section~\ref{subsec:y6_source_selection}, with an effective number density of $n_\mathrm{eff} = 8.3~\mathrm{arcmin^{-2}}$ and shape noise per component of $\sigma_e = 0.289$~\citep{DESY6_shear}. Following the fiducial analysis, the galaxies are divided in four tomographic redshift bins, shown in Figure~\ref{fig:nz_uncertainty} with roughly the same number of galaxies.

We define the weak lensing ($\kappa$) and galaxy clustering ($g$) kernels as
\begin{align}\label{eq:kernels}
    W^i_\kappa(\chi) &= \frac{3H_0^2\Omega_{\rm m}}{2}\frac{\chi}{a(\chi)}\int_\chi^{\chi_H}d\chi'\frac{\chi' - \chi}{\chi}n_\mathrm{source}^i(z(\chi'))\frac{dz}{d\chi'}, \\
    W^i_g(\chi) &= b^in_\mathrm{lens}^i(z(\chi))\frac{dz}{d\chi},
\end{align}
where $\chi$ is the comoving radial distance, $\chi_H$ is the current Hubble radius, and $b^i$ is the linear galaxy bias, assumed to be a constant in our analysis. We denote the normalized redshift density of galaxies used to calculate the shear and clustering signals as $n^i_\mathrm{source}(z)$ and $n^i_\mathrm{lens}(z)$, respectively. In the lens-equals-sources scenario, these two densities are equal.

\subsection{Data Vector Modelling}
\label{subsec:datavector_modeling}

We compute the configuration space angular two-point correlation function between galaxies' shapes, positions, and their cross correlations, denoted as $\xi^{ij}_{\pm}(\theta)$, $w^{i}(\theta)$, and $\gamma^{ij}_t(\theta)$. These are computed in the curved-sky formalism as
\begin{align}
    w^{i}(\theta) &= \sum_\ell \frac{2\ell + 1}{4\pi}P_{\ell}(\cos\theta)C^{ii}_{gg}(\ell), \\
    \gamma_t^{ij}(\theta) &= \sum_\ell \frac{2\ell + 1}{4\pi\ell(\ell + 1)}P^{2}_{\ell}(\cos\theta)C^{ij}_{g \rm E}(\ell), \\
    \xi^{ij}_\pm(\theta) &= \sum_\ell \frac{2\ell + 1}{4\pi\ell^2(\ell + 1)^2} ({G}^{+}_{\ell,2}(\theta) \pm {G}^{-}_{\ell,2}(\theta)) \nonumber\\ &\times(C^{ij}_{\rm EE}(\ell) \pm C^{ij}_{\rm BB}(\ell)),
\end{align}
where $P_\ell(x)$ are the standard Legendre polynomials, $P^2_\ell(x)$ are the associated Legendre polynomials with $m=2$, and the functions ${G}^{\pm}_{m,\ell}$ are convenient redefinitions of spherical harmonics given in \cite{Stebbins1996}, and $C^{ij}_{AB}(\ell)$ are the angular power spectra associated to the projected fields $A$ and $B$: $\rm E$ and $\rm B$ denote the E- and B-modes of the ellipticity field, $g$ denotes the galaxy density field. These functions are evaluated in the volume-averaged centers of 20 logarithmically-spaced angular bins between $2.5'$ and $250'$.

For cosmic shear and galaxy-galaxy lensing, the correlation function multipoles $C^{ij}_{AB}(\ell)$ are calculated using the Limber approximation,
\begin{equation}\label{eq:cl_ab}
    C^{ij}_{AB}(\ell) = \int d\chi \frac{W^i_A(\chi)W^j_B(\chi)}{\chi^2}P_{m,\mathrm{NL}}\left(k=\frac{\ell + 0.5}{\chi}, z(\chi)\right),
\end{equation}
where $P_{m, \mathrm{NL}}(k, z)$ is the nonlinear matter power spectrum. For galaxy clustering, we employ the full calculation of the correlation functions using the FFTLog algorithm~\citep{cosmolike_nonlimber}.

We include several systematic effects in the data vector calculation. Intrinsic alignment refers to the presence of correlations in galaxies' shapes induced not by the weak lensing effect, but rather by local gravitational tidal fields~\citep{hirata_ia}. Since the ellipticity field is a combination of the cosmic shear and intrinsic alignment contributions, the harmonic space correlation functions are given by
\begin{equation}
    C^{ij}_{\rm EE} = C^{ij}_{\kappa\kappa} + C^{ij}_{\kappa I_E} + C^{ij}_{I_E\kappa} + C^{ij}_{I_EI_E},
\end{equation}
where $I_{E/B}$ denotes the $E/B$ modes in the intrinsic shape field, $C^{ij}_{I_EI_E}$ is the autocorrelation power spectrum of $I_E$, and $C^{ij}_{\kappa I_E}$ is the correlation between the weak lensing shear field in the tomographic bin $i$ with the intrinsic shape field in the bin $j$. Galaxy-galaxy lensing is similarly affected, substituting $C^{ij}_{g\rm E} = C^{ij}_{g\kappa} + C^{ij}_{gI_E}$. We adopt the Tidal Alignment and Tidal Torquing (TATT) model, in which the intrinsic shape field is a second-order expansion on the tidal field $s_{ij}$. We can write the correlations as
\begin{align}
    C_{I_EI_E}^{ij}(\ell) &= \int d\chi \frac{W^i_I(\chi)W^j_I(\chi)}{\chi^2}P_{I_EI_E}\left(k=\frac{\ell + 0.5}{\chi}, z(\chi)\right), \\
    C_{I_BI_B}^{ij}(\ell) &= \int d\chi \frac{W^i_I(\chi)W^j_I(\chi)}{\chi^2}P_{I_BI_B}\left(k=\frac{\ell + 0.5}{\chi}, z(\chi)\right), \\
    C_{\kappa I_E}^{ij}(\ell) &= \int d\chi \frac{W^i_\kappa(\chi)W^j_{I_E}(\chi)}{\chi^2}P_{\kappa I_E}\left(k=\frac{\ell + 0.5}{\chi}, z(\chi)\right),
\end{align}
where $W^i_I(\chi) = n_\mathrm{source}^i(z(\chi))dz/d\chi$, and the 3D power spectra $P_{I_EI_E}$, $P_{I_EI_E}$, and $P_{I_BI_B}$ are given in \cite{Blazek2019Tatt}. The 3D power spectra contain multiple terms coming from the tidal tensor expansion. Each term is modulated by power-law amplitudes: $C_1(z)$ for the alignment term, $C_2(z)$ for the torquing term, and $C_{1\delta}$ for the large-scale correlations between the shape field and the underlying density field. These amplitudes are modelled as power laws,
\begin{align}
    C_1(z) &= -A_1\frac{\bar C_1\rho_\mathrm{cr}\Omega_{\rm m}}{D(z)}\left(\frac{1+z}{1+z_p}\right)^{\eta_1}, \\
    C_2(z) &= A_2\frac{\bar C_1\rho_\mathrm{cr}\Omega_{\rm m}}{D^2(z)}\left(\frac{1+z}{1+z_p}\right)^{\eta_2}, \\
    C_{1\delta}(z) &= b_\mathrm{TA}C_1(z)
\end{align}
where $\bar C_1\rho_\mathrm{cr} = 0.01389$ is a normalization constant chosen to match SuperCOSMOS observations~\citep{SuperCOSMOS_ia}, $z_p$ is an arbitrary pivot redshift, $D(z)$ is the normalized growth factor, and $A_{1,2}$ and $\eta_{1,2}$ are parameters to be sampled in the analysis.

Multiplicative shear bias denotes uncertainties the shear field coming from uncertainties in galaxy shape measurement~\citep{Yamamoto2025}. This is a systematic effect parametrized by $m^i$, and the predictions for cosmic shear and galaxy-galaxy lensing are corrected by
\begin{align}
    \xi^{ij}_\pm &\rightarrow (1 + m^i)(1 + m^j)\xi^{ij}_\pm, \\
    \gamma_t^{ij} &\rightarrow (1 + m^j)\gamma_t^{ij}.
\end{align}
The parameters $m^i$, one for each tomographic source bin, are to be sampled in the analysis.

Galaxy bias scheme gives the relation between the cosmological matter density field $\delta_m$ and the observed galaxy density field $\delta_g$, where the latter is a tracer of the former~\citep{Desjacques2018}. As already mentioned, for the theoretical predictions, we use a simple linear galaxy bias model valid at large scales, with one parameter $b^i_1$ $(i=1,\ldots,4)$ per tomographic lens bin.

Uncertainties in redshift measurement are parameterized by the shift parameters $\Delta z_\mathrm{source}^i$ and $\Delta z_\mathrm{lens}^i$. In the calculation of the shear and density kernels in Equations~\ref{eq:kernels}, we substitute $n^i(z) \rightarrow n^i(z + \Delta z^i)$ for both sources and lenses, and sample over the shift parameters in the analysis~\citep{DESY3_3x2pt}. This is different than the fiducial DES-Y6 analysis, in which uncertainties in photo-z are parameterized by amplitudes of precomputed Principal Components based on different realizations of the $n^i(z)$~\citep{Yin2025, Bernstein2026}. While other works have shown the importance of adopting this Principal Component Analysis (PCA) for marginalizing photo-z uncertainties in Stage-IV surveys~\citep{roman_pca_photoz, lsst_pca_photoz}, we adopt the simpler $\Delta z^i$ parameterization in this forecast work, and leave the implementation of the PCA method for future work. The priors on $\Delta z_\mathrm{source}^i$ are thus taken from the DES-Y3 analysis~\citep{DESY3_3x2pt}.

For the simulated analysis, we use the \texttt{CoCoA} pipeline to compute a data vector in a fiducial cosmology shown in Table~\ref{tab:priors}.

\subsection{Covariance Matrix}
\label{subsec:cosmocov_covariance}

We use the analytic covariance calculation implemented in \texttt{CosmoCov}~\citep{cosmocov}. We assume an effective survey area of $4031~\mathrm{arcmin}^2$ and effective number densities of each tomographic bin of $\bar{n}^1 = 2.05$, $\bar{n}^2 = 2.10$, $\bar{n}^3 = 2.14$ and $\bar{n}^4 = 2.32$ ${\rm arcmin}^{-2}$. To compute the covariance, we assume the same cosmology as in the fiducial data vector generation. The fiducial IA parameters are $A_1 = 0.606$, $\eta_1 = -1.515$, and the fiducial linear bias parameters are $b_1^1 = 1.15$, $b_1^2 = 1.22$, $b_1^3 = 1.42$, and $b_1^4 = 1.64$. These bias values correspond to the medians of the samples computed via Eqs.~\eqref{eq:b1_equation_1} and \eqref{eq:bg_projection} at the {\tt\string Bolshoi-Planck} cosmology, combining the 2500 HOD realizations with the 2500 $n^i(z)$ ($i=1,\ldots,4$) realizations shown in Figure~\ref{fig:nz_uncertainty}. The fiducial photo-z and multiplicative shear bias parameters are chosen as zero. We assume a shape noise per component of $\sigma_e = 0.289$. Following~\cite{cosmolike}, the covariance matrix is computed with three terms: Gaussian, non-Gaussian without survey window effects, and the super-sample term, which encodes the uncertainty induced by large-scale modes that do not fit into the survey footprint.

\subsection{Parameter Inference}
\label{subsec:parameter_inference}

Having generated the fiducial correlation functions, we organize them into a column data vector,

\begin{equation}
    \mathbf{D} = \{\xi^{ij}_+(\theta), \xi^{ij}_-(\theta), w^i(\theta), \gamma_t(\theta)\}.
\end{equation}

With the covariance matrix $\mathrm{Cov}$ from \texttt{CosmoCov}, we assume a Gaussian likelihood $\mathcal{L}$,
\begin{equation}
    -2\ln\mathcal{L} = (\mathbf{M}(\boldsymbol\theta) - \mathbf{D})^\mathrm{T} \cdot \mathrm{Cov}^{-1} \cdot (\mathbf{M}(\boldsymbol\theta) - \mathbf{D}),
\end{equation}
where $\boldsymbol{\theta}$ denotes the vector of model and nuisance parameters, $\mathbf{M}(\boldsymbol{\theta})$ is the prediction for the 2-point correlation functions assuming the parameters $\boldsymbol{\theta}$, $\mathrm T$ denotes matrix transposition, and $\cdot$ denotes matrix multiplication.

\begin{table}[ht!]
    \centering
    \begin{tabular}{|c|c|}
        \hline
        Parameter & Prior \\
        \hline
        $\Omega_{\rm m}$ & $\mathcal{U}[0.1, 0.6]$ \\ \hline
        $\Omega_b$ & $\mathcal{U}[0.03, 0.07]$ \\ \hline
        $10^9A_s$ & $\mathcal{U}[0.5, 5.0]$ \\ \hline
        $n_s$ & $\mathcal{U}[0.93, 1.00]$ \\ \hline
        $h$ & $\mathcal{U}[0.58, 0.80]$ \\ \hline
        $w_0$ & $\mathcal{U}[-2, -1/3]$ \\ \hline
        $w_0 + w_a$ & $\mathcal{U}[-5, -0.01]$ \\ \hline
        $\sum m_\nu \; (\mathrm{eV})$ & $\delta_D(0.06)$ \\ \hline
        \hline
        $\Delta z_\mathrm{source}^1$ & $\mathcal{N}[0, 0.018]$ \\ \hline
        $\Delta z_\mathrm{source}^2$ & $\mathcal{N}[0, 0.015]$ \\ \hline
        $\Delta z_\mathrm{source}^3$ & $\mathcal{N}[0, 0.011]$ \\ \hline
        $\Delta z_\mathrm{source}^4$ & $\mathcal{N}[0, 0.017]$ \\ \hline
        $m^1$ & $\mathcal{N}[-0.0034, 0.0058]$ \\ \hline
        $m^2$ & $\mathcal{N}[0.0065, 0.0066]$ \\ \hline
        $m^3$ & $\mathcal{N}[0.0159, 0.0059]$ \\ \hline
        $m^4$ & $\mathcal{N}[0.0017, 0.0122]$ \\ \hline
        $A_{1,2}$ & $\mathcal{U}[-5, 5]$ \\ \hline
        $\eta_{1,2}$ & $\mathcal{U}[-5, 5]$ \\ \hline
        $b_\mathrm{TA}$ & $\mathcal{U}[0, 2]$ \\ \hline
        $\Delta z_\mathrm{lens}^1$ & $\mathcal{N}[0, 0.004]$ \\ \hline
        $\Delta z_\mathrm{lens}^2$ & $\mathcal{N}[0, 0.003]$ \\ \hline
        $\Delta z_\mathrm{lens}^3$ & $\mathcal{N}[0, 0.003]$ \\ \hline
        $\Delta z_\mathrm{lens}^4$ & $\mathcal{N}[0, 0.005]$ \\ \hline
        $\Delta z_\mathrm{lens}^5$ & $\mathcal{N}[0, 0.01]$ \\ \hline
        $b_1^i$ ($i=1,\ldots,4$) & $\mathcal{U}[0.8, 3.0]$ \\ \hline
    \end{tabular}
    \caption{Priors for cosmological and nuisance parameters adopted in our analysis. The notation $\mathcal{U}[a, b]$ denotes an uniform distribution in the interval $[a, b]$, while $\mathcal{N}[\mu, \sigma]$ denotes a normal distribution with mean $\mu$ and standard deviation $\sigma$, and $\delta_D(x)$ denotes a Dirac delta function (\textit{i.e.} the parameter is fixed). In the lens-equals-sources analysis, the parameters $\Delta z^i_\mathrm{lens}$ are taken to be equal to $\Delta z^i_\mathrm{source}$. Here we adopt the $\sigma$ values of the lens photo-z shift parameter priors from the redMaGiC lens sample \citep{DESY3_3x2pt}. The $b_1^{i}$ priors above are for the standard $3\times 2$-point and lens-equal-source without $b_1$ informed prior analyses. }
    \label{tab:priors}
\end{table}

We adopt priors on cosmological and nuisance parameters, shown in Table~\ref{tab:priors}. We then use Markov Chain Monte Carlo techniques, specifically the Metropolis-Hastings algorithm implemented in \texttt{Cobaya}, to sample the posterior distribution. We use the Gelman-Rubin criterion \citep{Gelman1992} to assess convergence of the chains when $|R-1| < 0.01$. We then use the kernel density estimation algorithm implemented in \texttt{GetDist}\footnote{\url{https://getdist.readthedocs.io/en/latest/}} \citep{Lewis2025} to produce the results shown in the following Section.

\section{Results} \label{sec:results}

In this section, we present the inference results of both cosmological and nuisance parameters in the context of lens-equal-source. We study the impact of the derived informed priors of linear galaxy biases $b_1$ via our HOD constraints on those results, and compare our forecasts to those from the standard weak lensing and galaxy clustering analyses, where lens and source galaxy samples are separated. We perform various kinds of forecasts with different cosmological models and combinations of statistics.   

\subsection{$3 \times 2$-point $\Lambda \rm CDM$} \label{subsec:LambdaCDM}
We first show the forecast results of $\Lambda$CDM cosmological model. Here we prepare our simulated $3\times 2$-point data vector ($\{\xi_{\pm}, \gamma_{\rm t}, w\}$, generated by the {\tt\string CoCoA} pipeline as described in Section~\ref{subsec:datavector_modeling}) at fiducial cosmology and nuisance parameters for both the lens-equal-source and standard scenarios. The two fiducial data vectors are of different sizes because in the standard case, the lens galaxy sample is divided into five tomographic bins in the DES Y6 analyses, while in the lens-equal-source case, we only have four lens tomographic bins which are identical to the source tomographic bins.

Similarly, we prepare two analytical covariance matrices using {\tt\string CosmoCov} as introduced in Section~\ref{subsec:cosmocov_covariance} at fiducial cosmology parameters. The two covariance matrices correspond to the standard $3\times 2$-point and lens-equal-source analyses respectively, with characteristics of the source and lens samples following the DES Y6 data \citep{DESY6_3x2pt}. Both covariance matrices have non-Gaussian contributions, including the connected non-Gaussian part and the super-sample covariance component.

Unless mentioned otherwise, the above presented two simulated fiducial data vectors and covariance matrices will be utilized throughout the rest of the forecast tasks.

During the parameter inference, we apply the following angular scale cuts scheme to our forecasts: 
\begin{enumerate}
    \item For the standard $3\times 2$-point analyses, we follow the angular scale cuts scheme of linear galaxy bias modeling in \cite{DESY6_3x2pt}, where the smallest angular separation varies for each tomographic bin and the largest angular separation is fixed to be $250^{\prime}$. 
    \item For the lens-equal-source $3\times 2$-point analyses,  by definition we have the same scale cuts scheme for $\xi_{\pm}(\theta)$ as in the standard analyses. Again we follow \cite{DESY6_3x2pt} and adopt its scale cuts in 3D space: 9 Mpc/h for $w(\theta)$ and 6 Mpc/h for $\gamma_{\rm t}(\theta)$ for the linear galaxy bias modeling. We assume the fiducial cosmology to calculate the comoving distance, then compute the corresponding angular scale cuts for each source tomographic bin weighted by its source redshift distribution.
\end{enumerate}
These angular scale cuts are used consistently throughout the rest of the forecasts.

\begin{figure*}[ht!]
    \centering
    \includegraphics[width=\linewidth]{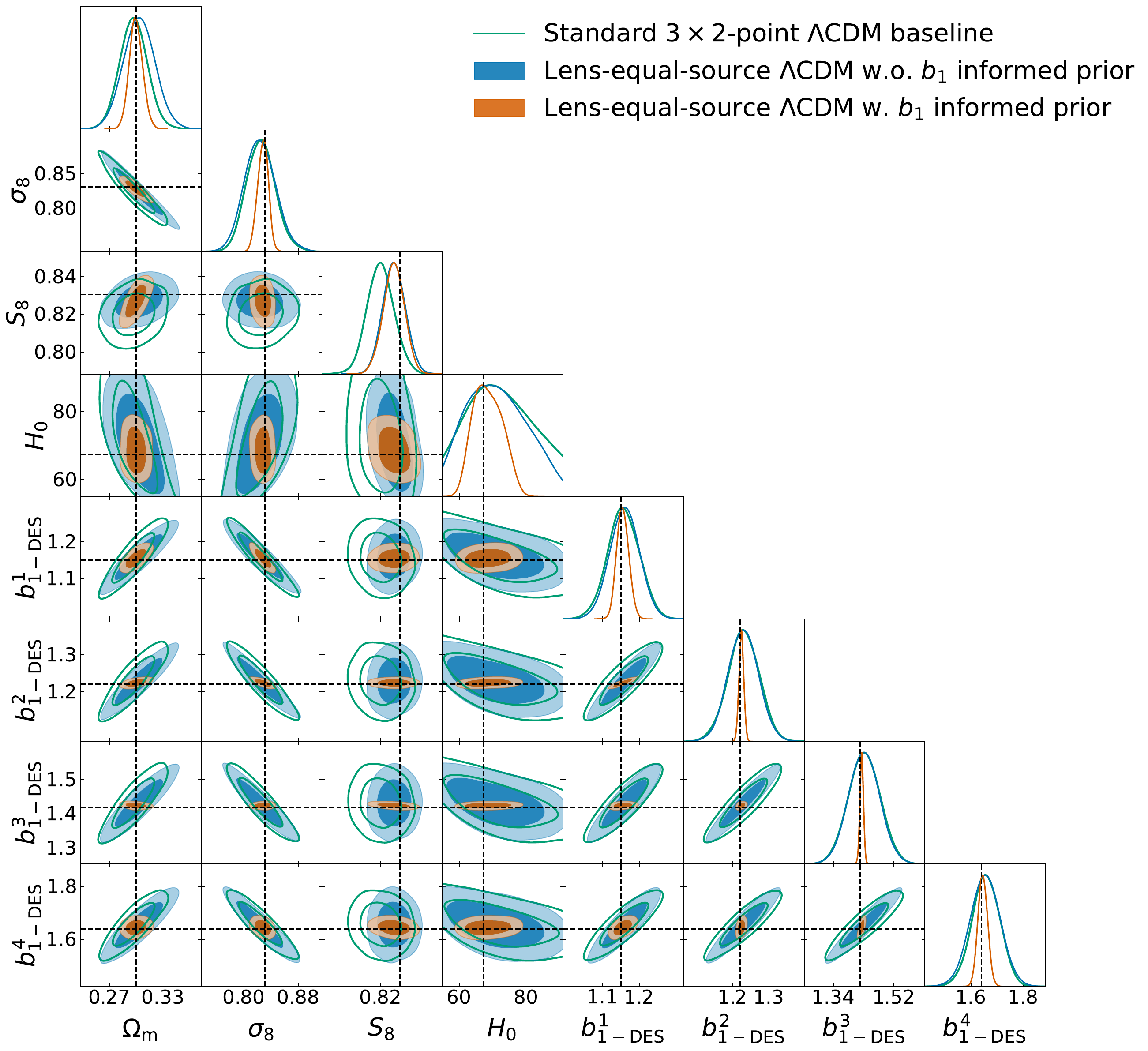}
    \caption{Marginalized posterior credible intervals (68\% and 95\%) for the $3 \times 2$-point forecasts on selected cosmological parameters of the $\Lambda$CDM model and the four tomographic linear galaxy biases. The green solid line contours are for the standard $3 \times 2$-point analyses, forecasting DES Y6 results. The blue filled contours are for the lens-equal-source counterpart without using the informed priors on $b_1^i$ ($i=1,\ldots,4$), while the orange filled contours adopt the informed prior on $b_1^i$ ($i=1,\ldots,4$). Interested readers can refer to Table~\ref{tab:cosmology_constraints} for the quantitative summary of inference for all cosmology and nuisance parameters. The intersections of the black dashed lines mark the fiducial cosmological and bias parameters.}
    \label{fig:3x2pt_lambdacdm_cosmology}
\end{figure*}

With this framework established, we first perform parameter inference under a $\Lambda$CDM model using the priors listed in Table~\ref{tab:priors} (excluding $w_0$ and $w_a$), and present the resulting cosmological constraints in Figure~\ref{fig:3x2pt_lambdacdm_cosmology}.
In this figure, we show three posterior distributions: the standard $3\times 2$-point results, the lens-equal-source results without the informed prior on $b_1$ and the lens-equal-source results with the informed prior on $b_1$.  
\begin{table*}[ht!]
    \centering
    \begin{tabular}{c|c|c|c}
    \hline
    \hline
    \multicolumn{4}{c}{$\Lambda$CDM $3\times 2$-point} \\
    \hline
     {\rm Parameters} & {\rm Standard} $3\times 2$-point & {\rm Lens-equal-source w.o. $b_1^i$ informed priors} & {\rm Lens-equal-source w. $b_1^i$ informed priors} \\
     $\Omega_{\rm m}$  &  $0.296^{+0.015}_{-0.015}$ $(5.16\%)$ & $0.303^{+0.018}_{-0.018}$ $(5.88\%)$ & $0.300^{+0.007}_{-0.007}$ $(2.47\%)$ \\
     $10^9A_s$ & $1.935^{+0.242}_{-0.296}$ $(13.74\%)$ & $1.981^{+0.266}_{-0.309}$ $(14.51\%)$& $2.093^{+0.188}_{-0.200}$ $(9.28\%)$\\
     $\sigma_8$  &  $0.825^{+0.021}_{-0.021}$ $(2.56\%)$ & $0.823^{+0.022}_{-0.023}$ $(2.79\%)$ & $0.828^{+0.008}_{-0.007}$ $(0.93\%)$\\
     $S_8$ & $0.820^{+0.007}_{-0.007}$ $(0.89\%)$ & $0.827^{+0.006}_{-0.006}$ $(0.74\%)$ & $0.827^{+0.006}_{-0.006}$ $(0.67\%)$\\
     $H_0$ & $72.21^{+9.49}_{-10.44}$ $(13.80\%)$ & $70.84^{+8.19}_{-10.55}$ $(13.23\%)$& $68.32^{+4.36}_{-4.50}$ $(6.48\%)$\\
     $\Omega_b$ & $0.044^{+0.007}_{-0.010}$ $(20.22\%)$ & $0.045^{+0.008}_{-0.012}$ $(21.80\%)$ & $0.043^{+0.007}_{-0.008}$ $(17.42\%)$ \\
     $n_s$ & $0.960^{+0.046}_{-0.050}$ $(5.01\%)$ & $0.958^{+0.046}_{-0.050}$ $(4.99\%)$ & $0.971^{+0.027}_{-0.027}$ $(2.77\%)$ \\
     $\Delta z_s^1$ & $-0.0078^{+0.0146}_{-0.0148}$ & ${2.732\times10^{-5}}^{+0.0050}_{-0.0050}$ & $0.0007^{+0.0039}_{-0.0039}$ \\
     $\Delta z_s^2$ & $-0.0023^{+0.0067}_{-0.0068}$ & $-0.0001^{+0.0064}_{-0.0063}$ & $0.0008^{+0.0048}_{-0.0049}$\\
     $\Delta z_s^3$ & $0.0006^{+0.0062}_{-0.0062}$ & ${-1.144\times10^{-5}}^{+0.0066}_{-0.0069}$ & $0.0007^{+0.0056}_{-0.0055}$\\
     $\Delta z_s^4$ & $0.0042^{+0.0101}_{-0.0103}$ & $0.0002^{+0.0091}_{-0.0088}$ & $0.0011^{+0.0081}_{-0.0084}$\\
     $b_1^1$ & $1.155^{+0.045}_{-0.042}$ ($3.78\%$) & $1.161^{+0.041}_{-0.041}$ ($3.52\%$) & $1.154^{+0.016}_{-0.016}$ ($1.38\%$)\\
     $b_1^2$ & $1.227^{+0.044}_{-0.042}$ ($3.50\%$) & $1.230^{+0.041}_{-0.042}$ ($3.38\%$) & $1.224^{+0.006}_{-0.007}$ ($0.52\%$)\\
     $b_1^3$ & $1.430^{+0.047}_{-0.046}$ ($3.28\%$) & $1.432^{+0.046}_{-0.046}$ ($3.20\%$) & $1.424^{+0.005}_{-0.005}$ ($0.37\%$)\\
     $b_1^4$ & $1.654^{+0.054}_{-0.052}$ ($3.19\%$) & $1.655^{+0.057}_{-0.058}$ ($3.47\%$) & $1.644^{+0.018}_{-0.019}$ ($1.13\%$)\\
     \hline
     \hline
     \multicolumn{4}{c}{$w_0w_a$CDM $3\times 2$-point} \\
     \hline
     {\rm Parameters} & {\rm Standard} $3\times 2$-point & {\rm Lens-equal-source w.o. $b_1^i$ informed priors} & {\rm Lens-equal-source w. $b_1^i$ informed priors} \\
     $\Omega_{\rm m}$  &  $0.291^{+0.023}_{-0.025}$ $(8.14\%)$ & $0.310^{+0.026}_{-0.027}$ $(8.54\%)$ & $0.308^{+0.022}_{-0.024}$ $(7.54\%)$ \\
     $10^9A_s$ & $1.911^{+0.254}_{-0.288}$ $(14.17\%)$ & $1.967^{+0.297}_{-0.389}$ $(17.42\%)$& $2.103^{+0.218}_{-0.212}$ $(10.24\%)$\\
     $\sigma_8$  &  $0.826^{+0.027}_{-0.028}$ $(3.30\%)$ & $0.816^{+0.030}_{-0.031}$ $(3.71\%)$ & $0.821^{+0.023}_{-0.023}$ $(2.81\%)$\\
     $S_8$ & $0.814^{+0.013}_{-0.012}$ $(1.54\%)$ & $0.828^{+0.012}_{-0.012}$ $(1.54\%)$ & $0.831^{+0.011}_{-0.010}$ $(1.24\%)$\\
     $w_0$ & $-0.964^{+0.339}_{-0.337}$ $(35.07\%)$ & $-0.899^{+0.273}_{-0.289}$ $(31.24\%)$ & $-0.949^{+0.202}_{-0.216}$ $(22.02\%)$\\
     $w_a$ & $-0.694^{+1.457}_{-1.213}$ & $-0.449^{+1.095}_{-0.991}$ & $-0.071^{+0.634}_{-0.546}$ \\
     $H_0$ & $70.55^{+7.35}_{-9.48}$ $(11.93\%)$ & $69.71^{+6.63}_{-13.61}$ $(14.52\%)$& $67.28^{+5.43}_{-6.15}$ $(8.61\%)$\\
     $\Omega_b$ & $0.041^{+0.005}_{-0.011}$ $(19.14\%)$ & $0.047^{+0.006}_{-0.017}$ $(24.78\%)$ & $0.043^{+0.005}_{-0.013}$ $(20.69\%)$ \\
     $n_s$ & $0.980^{+0.051}_{-0.056}$ $(4.94\%)$ & $0.961^{+0.051}_{-0.057}$ $(5.58\%)$ & $0.969^{+0.032}_{-0.030}$ $(3.21\%)$ \\
     \hline
     \hline
     \multicolumn{4}{c}{$\Lambda$CDM $2\times 2$-point} \\
     \hline
     {\rm Parameters} & {\rm Standard} $2\times 2$-point & {\rm Lens-equal-source w.o. $b_1^i$ informed priors} & {\rm Lens-equal-source w. $b_1^i$ informed priors} \\
     $\Omega_{\rm m}$  &  $0.303^{+0.018}_{-0.018}$ $(5.96\%)$ & $0.301^{+0.019}_{-0.020}$ $(6.54\%)$ & $0.302^{+0.008}_{-0.008}$ $(2.61\%)$ \\
     $10^9A_s$ & $2.028^{+0.265}_{-0.294}$ $(13.77\%)$ & $1.980^{+0.315}_{-0.362}$ $(17.11\%)$& $1.981^{+0.238}_{-0.264}$ $(12.67\%)$\\
     $\sigma_8$  &  $0.823^{+0.024}_{-0.023}$ $(2.84\%)$ & $0.822^{+0.026}_{-0.026}$ $(3.18\%)$ & $0.826^{+0.008}_{-0.009}$ $(1.00\%)$\\
     $S_8$ & $0.827^{+0.009}_{-0.009}$ $(1.12\%)$ & $0.828^{+0.007}_{-0.008}$ $(0.89\%)$ & $0.828^{+0.006}_{-0.006}$ $(0.74\%)$\\
     $H_0$ & $69.54^{+6.99}_{-11.18}$ $(13.06\%)$ & $70.54^{+6.24}_{-15.01}$ $(15.06\%)$& $71.03^{+7.41}_{-8.13}$ $(10.94\%)$\\
     $\Omega_b$ & $0.043^{+0.005}_{-0.013}$ $(20.52\%)$ & $0.045^{+0.006}_{-0.015}$ $(23.55\%)$ & $0.046^{+0.009}_{-0.011}$ $(22.15\%)$ \\
     $n_s$ & $0.961^{+0.050}_{-0.051}$ $(5.43\%)$ & $0.960^{+0.049}_{-0.062}$ $(5.78\%)$ & $0.959^{+0.036}_{-0.037}$ $(3.78\%)$ \\
     \hline
     \hline
    \end{tabular}
    \caption{Marginalized 1D cosmological constraints on the $\Lambda$CDM $3\times 2$-point, $2\times 2$-point and $w_0w_a$CDM $3\times 2$-point forecasts. We report the median values and 68\% ($1\sigma$) credible intervals for three distinct analysis configurations: (i) the standard analysis setup, (ii) the lens-equal-source utilizing uninformative priors on the tomographic linear galaxy bias, and (iii) the lens-equal-source incorporating our informed $b_1^i$ ($i=1,\ldots,4$) priors. The percentage values quoted above represent the ratio between half width of the 1$\sigma$ credible interval and the median value. We do not cite the percentage values for $\Delta z_s^i$ ($i=1,\ldots,4$) and $w_a$ because their fiducial values are close to 0 and this leads to meaningless ratio percentage. We also quote the marginalized posterior constraints on source photo-z uncertainty parameters and tomographic linear galaxy biases in the $\Lambda$CDM $3\times 2$-point case, corresponding to those shown in Figures~\ref{fig:3x2pt_lambdacdm_cosmology} and \ref{fig:3x2pt_lambdacdm_nuisance}, thus provide a quantification for the source redshift self-calibration and the strength of the informed priors on $b_1^i$ ($i=1,\ldots,4$).}
    \label{tab:cosmology_constraints}
\end{table*}

\begin{table*}[ht!]
    \centering
    \begin{tabular}{c|c|c|c}
    \hline
    \hline
    \multicolumn{4}{c}{$\Lambda$CDM $3\times 2$-point} \\
    \hline
     {\rm Figure of Merit (FoM)} & {\rm Standard} $3\times 2$-point & {\rm Lens-equal-source w.o. $b_1^i$ informed priors} & {\rm Lens-equal-source w. $b_1^i$ informed priors} \\
     $\Omega_{\rm m} - \sigma_8$  &  $8873.79$ $(\times 3.66)$ & $9527.62$ $(\times 3.41)$ & $32488.75$ \\
     \hline
     \hline
     \multicolumn{4}{c}{$w_0w_a$CDM $3\times 2$-point} \\
     \hline
     {\rm Figure of Merit (FoM)} & {\rm Standard} $3\times 2$-point & {\rm Lens-equal-source w.o. $b_1^i$ informed priors} & {\rm Lens-equal-source w. $b_1^i$ informed priors} \\
     $\Omega_{\rm m} - \sigma_8$  &  $4229.37$ $(\times 2.27)$ & $3888.71$ $(\times 2.47)$ & $9588.21$ \\
     $w_0 - w_a$ & $5.02$ $(\times 4.22)$ & $8.33$ $(\times 2.54)$ & $21.16$ \\
     \hline
     \hline
     \multicolumn{4}{c}{$\Lambda$CDM $2\times 2$-point} \\
     \hline
     {\rm Figure of Merit (FoM)} & {\rm Standard} $2\times 2$-point & {\rm Lens-equal-source w.o. $b_1^i$ informed priors} & {\rm Lens-equal-source w. $b_1^i$ informed priors} \\
     $\Omega_{\rm m} - \sigma_8$  &  $6362.05$ $(\times 4.19)$ & $6462.10$ $(\times 4.12)$ & $26631.24$ \\
     \hline
     \hline
    \end{tabular}
    \caption{Figure of Merit (FoM) on the $\Lambda$CDM $3\times 2$-point, $2\times 2$-point and $w_0w_a$CDM $3\times 2$-point forecasts. We report the FoM of the marginalized 2D parameter space $\Omega_{\rm m} - \sigma_8$ and $w_0 - w_a$ for three distinct analysis configurations: (i) the standard analysis setup, (ii) the lens-equal-source utilizing uninformative priors on the tomographic linear galaxy bias, and (iii) the lens-equal-source incorporating our informed $b_1^i$ ($i=1,\ldots,4$) priors. The multiplicative factor quoted after the FoM in the columns of the standard analysis and lens-equal-source without informed $b_1^i$ $(i=1,\ldots,4)$ priors represents the relative difference between that FoM and the one from the lens-equal-source with informed $b_1^i$ $(i=1,\ldots,4)$ priors.}
    \label{tab:cosmology_FoM}
\end{table*}

In the lens-equal-source results, our inference pipeline can recover the fiducial cosmology parameters without any biases and create no tension with the standard forecast results. One can observe that the lens-equal-source without $b_1$ informed prior case has a comparable constraining power on cosmologies against the standard case. This observation implies the potentiality of utilizing a single, well-calibrated galaxy sample to replace the two separate galaxy samples in the $3\times 2$-point analyses, thus reducing the efforts in calibrating an additional galaxy catalog. Nevertheless, our single mock DES Y6 source galaxy sample in this lens-equal-source work has aspects to be optimized for better constraining power. To name a few: 
\begin{enumerate}
    \item A better calibrated photo-z uncertainty in exchange for a smaller value of number density. This in principle can improve the constraints on cosmologies from lens-equal-source, and this point has been demonstrated from various aspects in previous works, e.g.~\cite{Ma2006, Myles2021, Zhang2023}, to name a few. 
    \item One can select a galaxy sample which possesses a higher galaxy bias value than the current DES Y6 source sample for the lens-equal-source study. The current source sample's $b_1$ values range from 1 to 2 across tomographic bins, while the lens sample's $b_1$ values range from 2 to 3. Higher $b_1$ values can potentially contribute to the Signal-to-Noise Ratio (SNR) of $\gamma_{\rm t}$ and $w$. We leave the investigation of this point to future work.
\end{enumerate}
Overall, how to compromise between the current lens and source samples' characteristics in order to create a single ``optimized" galaxy sample for the lens-equal-source study is an interesting but vast research topic. It is beyond the scope of this work and we will investigate it in our future research.

As the key result of this work, we find adding the informed priors on $b_1$ significantly contributes to the cosmology constraints (see orange filled contours in Figure~\ref{fig:3x2pt_lambdacdm_cosmology}). It mainly tightens the posterior along the $\Omega_{\rm m} - \sigma_8$ degeneracy direction, and thus improves the constraints on both $\Omega_{\rm m}$ and $\sigma_8$. It adds a $61.11\%$ improvement in $\Omega_{\rm m}$, $66.67\%$ improvement in $\sigma_8$ for the 1$\sigma$ credible interval compared to the lens-equal-source without $b_1$ informed priors case. Compared to the standard $3\times 2$-point baseline case, we find a $53.33\%$ improvement in $\Omega_{\rm m}$ and $64.29\%$ improvement in $\sigma_8$ for the 1$\sigma$ credible interval. On the other hand, since it does not contribute effectively to the degeneracy breaking in the $\Omega_{\rm m} - \sigma_8$ plane, adding $b_1$ informed priors does not help significantly in improving the constraint on $S_8$. Another note is that our $b_1$ informed priors change the unconstraining inference result on the Hubble parameter $H_0$ with the default prior in Table~\ref{tab:priors}, and can potentially serve as a complementary method for weak lensing probes to study the expansion rate of the Universe, though the uncertainty is still large compared to results from CMB \citep{Planck2018} or supernovae analyses \citep{Riess2022}. We present quantitative summaries of all forecast marginalized posteriors and Figures of Merit (FoM) throughout this section in Tables~\ref{tab:cosmology_constraints} and \ref{tab:cosmology_FoM} respectively. 

Further, we can observe in Figure~\ref{fig:3x2pt_lambdacdm_cosmology} that with the realistic mock DES Y6 source sample and the HOD approach described in Section~\ref{sec:mocks_construction} and Section~\ref{sec:hod_modeling}, our physics-informed priors on $b_1$ can produce significantly more stringent posteriors on $b_1$ themselves than the original uninformative uniform priors. This leads to the improvement in our cosmological constraints. The marginalized posterior of $b_{1-\rm DES}^i$ ($i=1,\ldots,4$) parameters is least constraining at the highest redshift tomographic bin. This is because our derived physics-informed $b^{\rm 3D}_1(z)$ (see Figure~\ref{fig:b1_3D_z}) has a larger statistical uncertainty at high $z$ values due to the sparsity of galaxies in the mock sample, and this larger statistical fluctuation at high $z$ propagates to the high redshift tomographic bins via line-of-sight projection. 

\begin{figure*}[ht!]
    \centering
    \includegraphics[width=\linewidth]{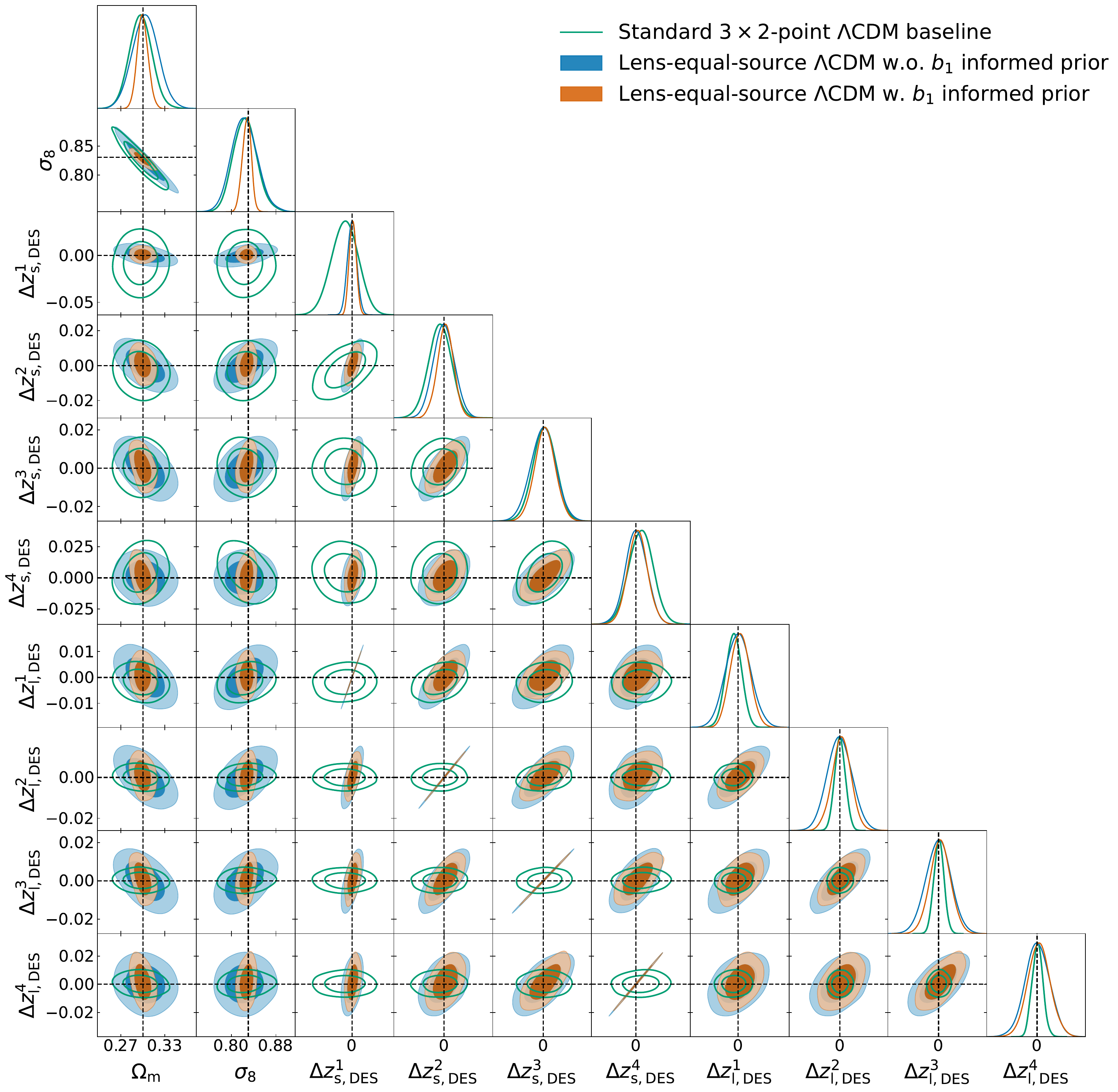}
    \caption{$3\times 2$-point lens-equal-source forecast on $\Omega_{\rm m}$, $\sigma_8$ and photo-z nuisance parameters of the $\Lambda$CDM model. Colors and styles of the contours exactly correspond to those in Figure~\ref{fig:3x2pt_lambdacdm_cosmology}. Here we mainly show the marginalized posteriors of shift parameters $\Delta z$ modeling the photo-z uncertainty. Among these parameters, the subscript ``s" of $\Delta z$ denotes the source sample while the subscript ``l" denotes the lens sample. The superscript $i$ going from 1 to 4 for all $\Delta z$ denotes the tomographic bins from low to high redshift. The intersections of the black dashed lines mark the fiducial cosmological and photo-z parameters.}
    \label{fig:3x2pt_lambdacdm_nuisance}
\end{figure*}

Besides the cosmological parameters, we also show inference results of some nuisance parameters in Figure~\ref{fig:3x2pt_lambdacdm_nuisance}. 
For the standard $3\times 2$-point analyses, there should be an additional $\Delta \rm z^5_{l, DES}$ and $b_{1-\rm DES}^5$ since it has five lens tomographic bins. However, as their inferred results are prior dominated and do not have correspondence in the lens-equal-source forecasts, we neglect them in Figure~\ref{fig:3x2pt_lambdacdm_nuisance} for a better visualization. Another point to note is that $\Delta \rm z^i_{l, DES}$ ($i=1,\ldots,4$) in lens-equal-source do not enter the posterior sampling, but are rather derived from $\Delta \rm z^i_{s, DES}$ ($i=1,\ldots,4$) through an identity relation. This can be proven by the perfect correlation shown in the $\Delta \rm z^i_{s, DES} - \Delta \rm z^i_{l, DES}$ ($i=1,\ldots,4$) planes for the lens-equal-source. We plot $\Delta \rm z^i_{l, DES}$ ($i=1,\ldots,4$) distributions of lens-equal-source in Figure~\ref{fig:3x2pt_lambdacdm_nuisance} to form a visual comparison between the $\Delta z$ priors of lens and source samples, where the former is much more stringent than the latter.  

In standard $3\times 2$-point analyses, the inferred results on the photo-z shift parameters $\Delta z$ are in general prior dominated \citep{DESY3_3x2pt, DESY6_3x2pt}, which is also demonstrated by the green solid line contours in Figure~\ref{fig:3x2pt_lambdacdm_nuisance} on $\Delta z_{\rm s, DES}$ parameters. However, we notice that there is a self-calibration effect on $\Delta z_{\rm s, DES}$ parameters from the lens-equal-source forecasts, particularly on $\Delta z^1_{\rm s, DES}$, and the self-calibration effect decreases drastically for higher redshift tomographic bins. It is clear that the $b_1$ informed priors do not affect this self-calibration effect. In Appendix~\ref{appendix:photo-z_self_calibration} we investigate the root of this phenomenon in the lens-equal-source context.

\subsection{$3 \times 2$-point $w_0w_a \rm CDM$}
\label{subsec:w0wacdm}
\begin{figure*}[ht!]
    \centering    \includegraphics[width=\linewidth]{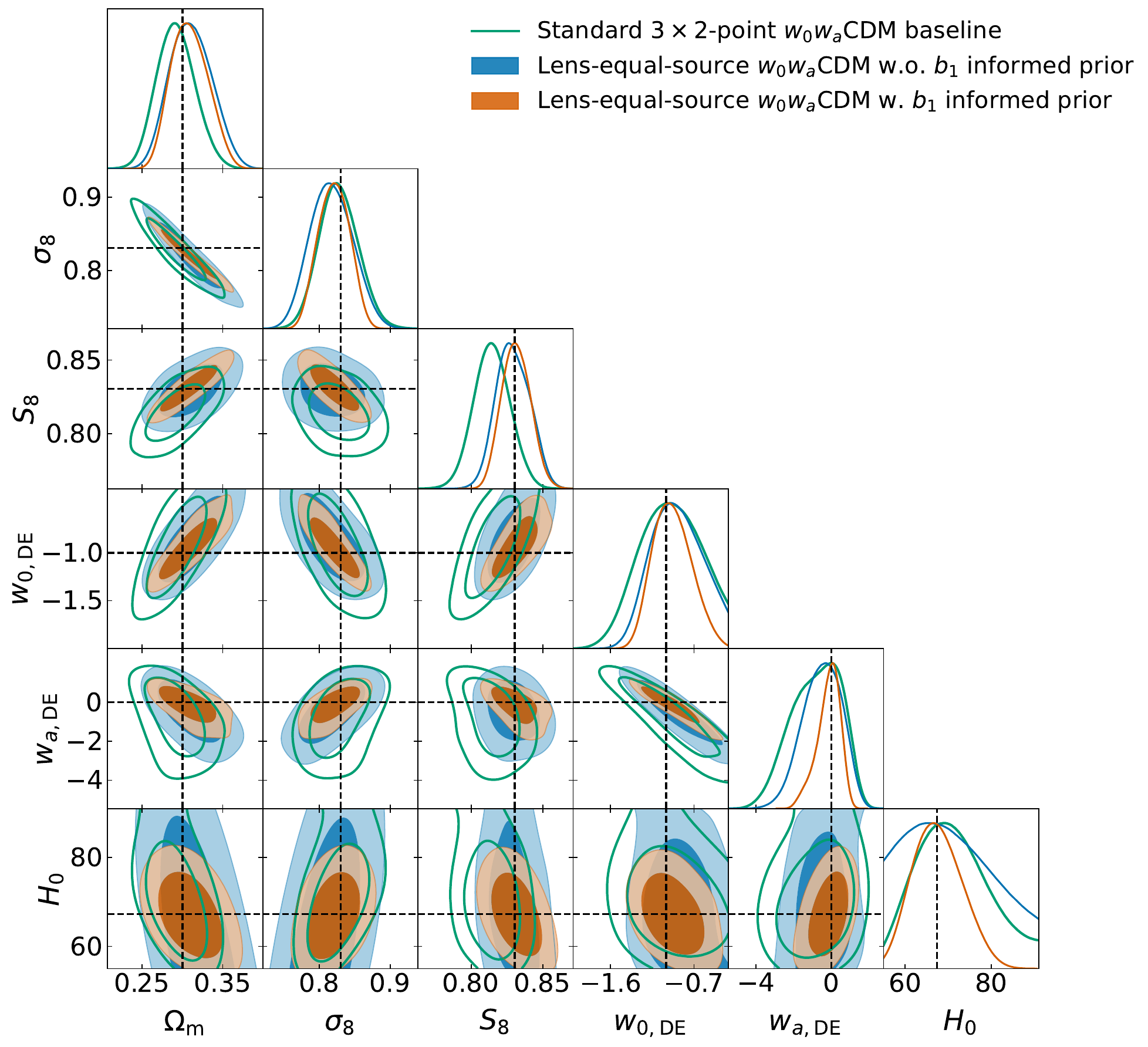}
    \caption{$3 \times 2$-point lens-equal-source forecast on the equation of state parameters in the $w_0w_a$CDM model, along with other cosmological parameters. The green solid line contour is the forecast for the standard DES Y6 $3 \times 2$-point analyses. The blue filled contour is for the lens-equal-source without using the informed priors on $b_1^i$ ($i=1,\dots,4$). The orange filled contour is for the lens-equal-source with the informed priors on $b_1^i$ ($i=1,\dots,4$). The intersection of the black dashed lines mark the fiducial parameter values.}
    \label{fig:3x2pt_w0waCDM_cosmology}
\end{figure*}
The time evolution of dark energy has attracted researchers' attention due to the latest DESI BAO constraints on the CPL parametrization of the dark energy \citep{Chevallier2001, Linder2003}
\begin{equation}
    \label{eq:CPL_w0wa}
    w(a) = w_0 + w_a(1-a) \ ,
\end{equation}
where $a$ is the scale factor, and $w_a=0$ controls the time evolution. With the combination of external datasets such as CMB and SNe, \cite{DESI_DR1, DESI_DR2, DESI_DE} have reported an increasingly enhanced evidence for the dynamical dark energy above. 

Here we would also like to investigate the statistical constraining power of the lens-equal-source $3\times 2$-point analysis, together with the informed $b_1$ priors, on this particular dark energy parametrization in Eq.\eqref{eq:CPL_w0wa}. We show our forecast on $w_0$ and $w_a$, together with other cosmological parameters in Fig~\ref{fig:3x2pt_w0waCDM_cosmology}. We observe that lens-equal-source with $b_1$ informed priors can improve the $w_0 - w_a$ constraints compared to the standard $3\times 2$-point setup and the lens-equal-source alone case. With lens-equal-source setup and the informed priors on $b_1$, we are able to achieve a 38.17$\%$ and 55.81$\%$ tighter constraints on $w_0$ and $w_a$ compared to the standard $3\times 2$-point respectively. These two numbers change to 25.62$\%$ and 43.43$\%$ when compared to the lens-equal-source without $b_1$ informed priors.

Conversely, opening two new dimensions in the cosmological parameter space introduces the degeneracy of $(w_0, w_a)$ with $\Omega_{\rm m}$ and $\sigma_8$. This weakens the constraining power provided by the informed galaxy bias priors on the matter density and clustering amplitude. Consequently, the resulting improvement is marginal compared to the baseline $\Lambda$CDM results (see Figure~\ref{fig:3x2pt_lambdacdm_cosmology} and $w_0w_a$CDM section in Table~\ref{tab:cosmology_constraints}).

\subsection{$2 \times 2$-point $\Lambda \rm CDM$}
\label{subsec:2x2pt}
In all the three different inference setups we have: standard $3\times2$-point baseline, lens-equal-source without an informed $b_1$ prior and lens-equal-source with an informed $b_1$ prior, the cosmic shear $\xi_{\pm}$ component has the same data vector. In this subsection, we remove the cosmic shear and evaluate the cosmological constraints derived from a $2\times2$-point forecast, through which we can avoid diluting the effects caused by modifying the lens sample (e.g.~switching to lens-equal-source) or tweaking the $b_1$ prior ($\xi_{\pm}$ is completely independent of the linear galaxy bias $b_1$).

\begin{figure}[ht!]
    \centering
    \includegraphics[width=0.95\linewidth]{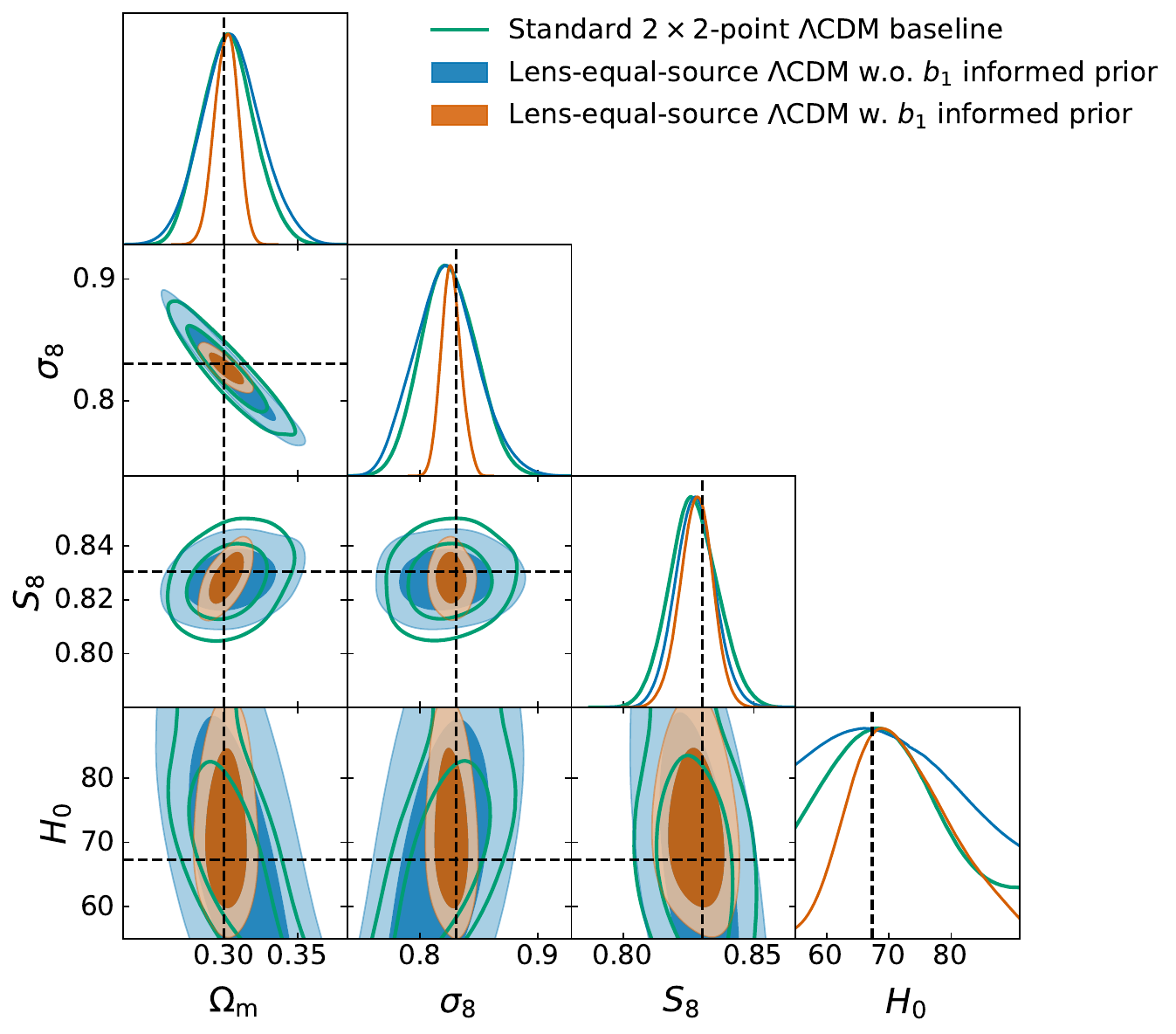}
    \caption{$2 \times 2$-point lens-equal-source forecast on cosmological parameters of the $\Lambda$CDM model. The green solid line contours are for the standard $2 \times 2$-point analyses, forecasting DES Y6 results. The blue filled contours are for the lens-equal-source without using the informed prior on $b_1^i$ ($i=1,\dots,4$). The orange filled contours are for the lens-equal-source with the informed prior on $b_1^i$ ($i=1,\dots,4$). The intersections of the black dashed lines mark the fiducial cosmological parameters.}
    \label{fig:2x2pt_lambdacdm_cosmology}
\end{figure}

We show the inferred cosmology marginalized posteriors in Figure~\ref{fig:2x2pt_lambdacdm_cosmology}. 
The lens-equal-source configuration without an informed $b_1$ prior yields slightly broader but highly comparable constraints on $\Omega_{\rm m}$ and $\sigma_8$ with respect to the standard baseline. Introducing the informed $b_1$ prior results in significant improvement on the constraints of the above two parameters. It adds a $58.97\%$ improvement in $\Omega_{\rm m}$, $67.31\%$ improvement in $\sigma_8$ for the 1$\sigma$ credible interval compared to the lens-equal-source without $b_1$ informed priors case. And a $55.56\%$ improvement in $\Omega_{\rm m}$, $63.83\%$ improvement in $\sigma_8$ for the 1$\sigma$ credible interval compared to the standard $2\times 2$-point baseline case. This verifies what we observed in the $3\times 2$-point analyses and reveals again the potentiality of the lens-equal-source strategy plus informed priors on galaxy biases.
 
\section{Conclusion} 
\label{sec:conclusion}
The central focus of this work is the development and application of physics-informed, simulation-driven priors on the linear galaxy bias $b_1$ to bridge the gap between galaxy formation and cosmological inference. By coupling the high-fidelity empirical galaxy formation predictions of the {\tt\string UniverseMachine} with the rigorous synthetic photometric injections of {\tt\string Balrog}, we successfully mapped the complex, nonlinear transfer functions between intrinsic physical properties and measured survey properties. This approach allowed us to accurately model the clustering and selection effects of flux-limited galaxy samples without making prior assumptions about the halo occupation distribution, yielding robust physical priors that account for critical small-scale physics.

We applied these physics-informed priors to a $3\times2$-point forecast within the highly promising lens-equal-source paradigm, utilizing the observational systematics of the DES Y6 data. By adopting the exact same galaxy sample for both foreground lenses and background sources, this specific approach compresses the systematic parameter space and bypasses the traditional separated samples that can potentially dilute cosmological constraining power. Our {\tt\string CoCoA}-based likelihood analyses demonstrated that a baseline lens-equal-source setup, even without informed priors, achieves cosmological constraints fully competitive with the standard approach that relies on decoupled samples.

The statistical strength of this methodology is revealed when the galaxy formation information priors and the lens-equal-source framework are combined. Incorporating the physics-informed $b_1$ priors yielded a 50$\%$ to 70$\%$ tightening of the $\Omega_{\rm m}$ and $\sigma_8$ credible intervals within the $\Lambda$CDM model, while simultaneously delivering substantially tighter constraints by approximately $40\%$ on the dark energy equation of state parameters $(w_0,w_a)$ in a $w_0w_a$CDM cosmology. Furthermore, the lens-equal-source configuration inherently facilitates a powerful self-calibration of source photo-$z$ uncertainties $(\Delta z)$, an effect we identified as being predominantly driven by the galaxy-galaxy lensing cross-correlation statistic $(\gamma_t)$ and complemented by galaxy clustering.

Looking ahead, we would like to apply this framework to actual DES Y6 and next-generation survey data such as Roman or LSST. However, to obtain a true ideal dataset for this analysis approach will require a strategic optimization of the target galaxy sample. To fully leverage this technique, the single galaxy sample must strike, on one aspect for example, a balance between retaining a high number density for statistical power and achieving precise photo-z calibration to reduce systematic errors. Incorporating tighter photo-z priors, such as those traditionally available for highly characterized, luminous lens samples, can yield even more stringent cosmological constraints. This suggests that exploring hybrid sample selections, where relatively high-density source samples are equipped with ultra-precise photometric/spectroscopic calibration, could be a highly effective avenue for future analyses. Finally, future iterations of this framework will look to implement a mode amplitude methodology to more robustly parameterize and marginalize over complex photo-$z$ uncertainties. 
 
\begin{acknowledgments}
We thank Alexandre Barthelemy, Peter Behroozi, Anik Halder, Andrew Hearin, Elisabeth Krause and Ravi K. Sheth for valuable conversations on this work. ZG acknowledges support via the funding from the U.S. Department of Energy Cosmic Frontier program, grant DE-SC002599. We gratefully acknowledge the DES Y6 redshift Working Group (WG) for providing the weak lensing source and lens redshift distributions utilized in this work. We would also like to thank the DES Y6 source sample selection and calibrations WG.

The simulations in this paper use High Performance Computing (HPC) resources supported by the University of Arizona TRIF, UITS, and RDI and maintained by the UA Research Technologies department. The simulations were analyzed in part on computational resources of the National Energy Research Scientific Computing Center (NERSC), a Department of Energy User Facility using NERSC award HEP-ERCAP0035553. We gratefully acknowledge the use of the MATPLOTLIB software package \citep{Hunter2007} and the GNU Scientific library \citep{Galassi2009}. This research has made use of the SAO/NASA Astrophysics Data System.

\end{acknowledgments}

\appendix
\section{Principal component analysis of the Halo Occupation Distribution ensemble}
\label{appendix:pca_for_hod}
\begin{figure}
    \centering
    \includegraphics[width=\linewidth]{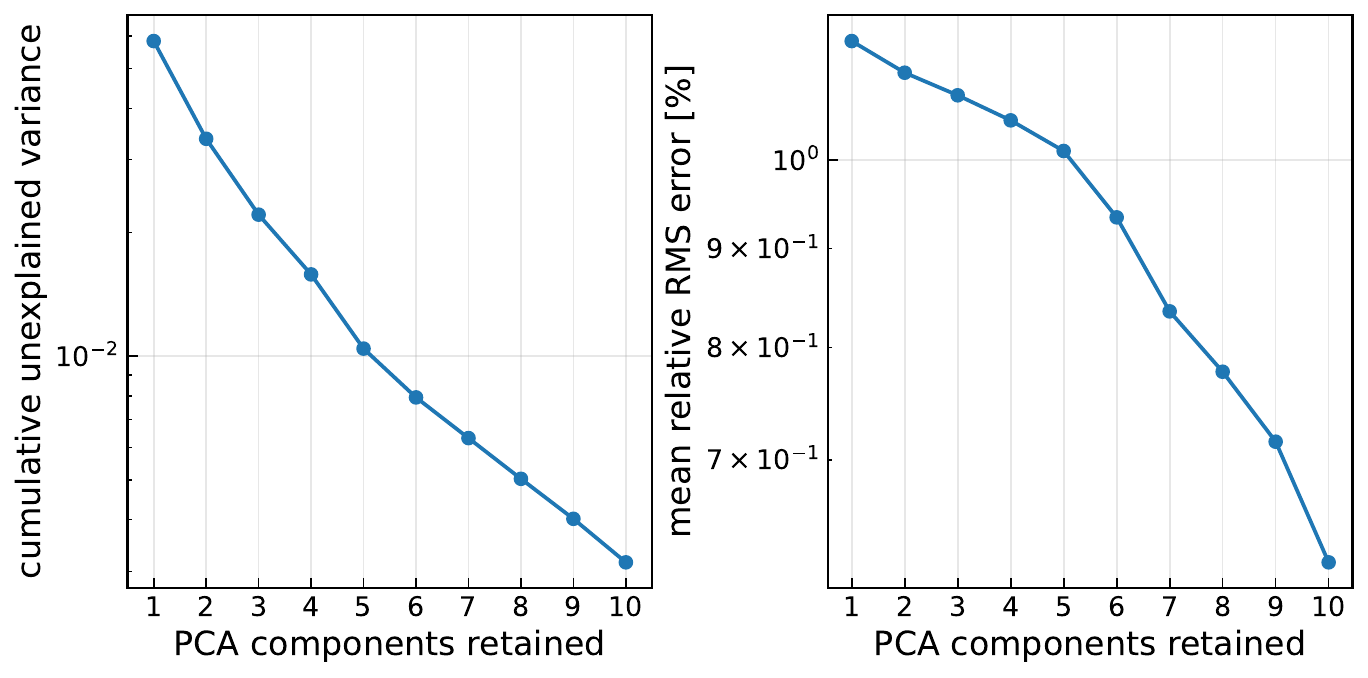}
    \caption{Diagnostics on the PCA application to the HOD realizations. The left panel shows the cumulative unexplained variance of the data set, i.e.~how does the fraction of the total realization-to-realization
    variance not yet captured vary as the number of retained PCA components increases. The right panel shows the mean relative RMS reconstruction error, averaged over all realizations, as a function of retained PCA component number.}
    \label{fig:hod_diagnostic_metric}
\end{figure}

\begin{figure}
    \centering
    \includegraphics[width=\linewidth]{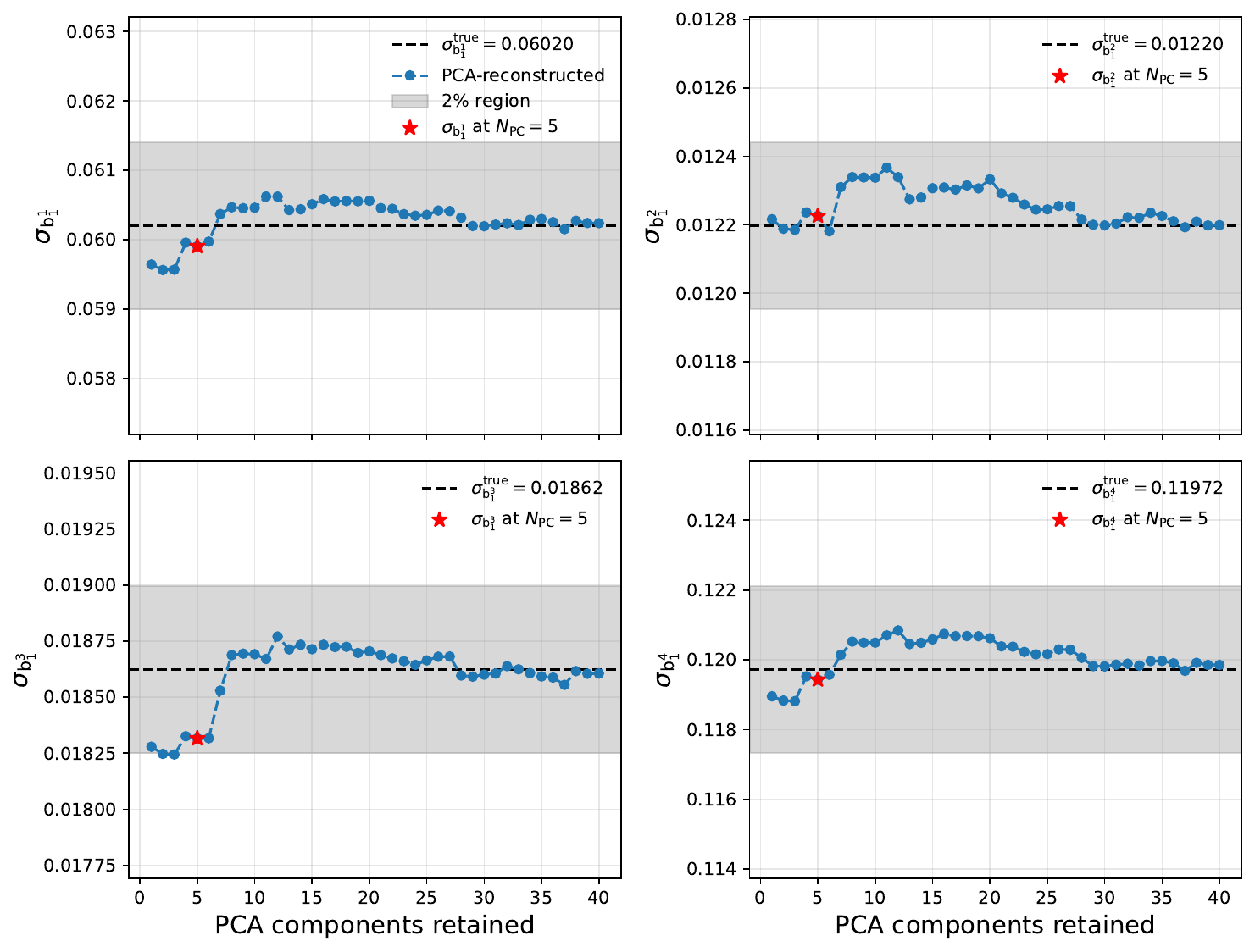}
    \caption{Standard deviations of the derived tomographic linear galaxy biases using PCA reconstruction as a function of retained PCA components number. The derivation is at the fiducial cosmology of {\tt\string Bolshoi-Planck} simulation and with the mean source redshift distribution of each tomographic bin. The horizontal black dashed lines indicate the benchmark galaxy bias standard deviations of each tomographic bin from the measured HOD realizations. Blue data points are the PCA reconstruction results. The red stars indicate the results where we use 5 PCA components, and the gray bands represent the 2$\%$ region around the benchmark values. The ratio of standard deviations between the PCA prediction and the true benchmark value is around 98$\%$ to $100\%$ across all tomographic bins. This implies that using 5 PCA components is sufficient for recovering the tomographic linear galaxy biases during the inference.}
    \label{fig:hod_pca_sigma_test}
\end{figure}

Principal component analysis (PCA) decomposes a set of correlated, high-dimensional observations into an orthogonal basis of modes ranked by the amount of sample variance each explains. Given $N$ realizations of a feature vector of dimension $D$, stacked into a data matrix $\mathbf{H}\in\mathbb{R}^{N\times D}$, we subtract the sample mean $\bar{\mathbf{h}}$ and perform a singular value decomposition of the
centered matrix,
\begin{equation}
  \mathbf{H}-\bar{\mathbf{h}} = \mathbf{U}\mathbf{S}\mathbf{V}^{\mathsf T} \ ,
\end{equation}
so that the rows of $\mathbf{V}^{\mathsf T}$ are the principal-component eigenvectors and the explained-variance fraction of mode $k$ is $S_k^2/\sum\limits_j S_j^2$. Any realization can then be approximated using only
the leading $n_{\rm pc}$ modes
\begin{equation}
  \mathbf{h} \;\approx\; \bar{\mathbf{h}} + \sum_{k=1}^{n_{\rm pc}} c_k\,\mathbf{V}^{\mathsf T}_k \ ,
  \label{eq:pca_recon}
\end{equation}
with per-realization coefficients $c_k = \mathbf{U}_k S_k$. In our application, Eq.\eqref{eq:pca_recon} is inverted: the $c_k$ become continuous, freely-sampled MCMC parameters, therefore acts as a smooth, differentiable function of a handful of amplitudes.

The tomographic galaxy bias calculation in this analysis is built from an ensemble of $N=2500$ HOD realizations measured from {\tt\string UniverseMachine} mock catalogs on the {\tt\string Bolshoi-Planck} simulation, tabulated at 20 scale factors spanning the redshift range $z = 0$ to $2$. We concatenate the 20 per-scale-factor segments from the same HOD realization (19 of length 24 mass bins and one of length 23 mass bins) and produce a single feature matrix $\mathbf{H}_{\rm hod}\in \mathbb{R}^{2500\times 479}$. Each of $\mathbf{H}_{\rm hod}$ is mean-subtracted and SVD-decomposed independently following Eq.\eqref{eq:pca_recon}. The leading modes capture the overwhelming majority of the sample variance: a single mode already explains 94.2\% of the HOD-shape variance across the 2500-realization ensemble, as shown in the left panel of Figure~\ref{fig:hod_diagnostic_metric}. In the right panel of Figure~\ref{fig:hod_diagnostic_metric}, we show another test metric which is the mean relative root-mean-square error across all mass and redshift bins
\begin{equation}
    \label{eq:pca_rms_error}
    \frac{1}{N_{\rm hod}}\sqrt{\sum_{i=1}^{N_{\rm hod}}\sum_{j=1}^{N_{\rm bin}}\sum_{k=1}^{N_z}\left(\frac{\langle N_{\rm tot, PCA}^i|M_j, z_k\rangle}{\langle N_{\rm tot, true}^i|M_j, z_k\rangle} - 1\right)^2} \ ,
\end{equation}
where $N_{\rm hod}$ is the number of HODs, $N_{\rm bin}$ is the number of mass bins of HODs at each redshift and $N_z$ is the number of redshift bins. This quantity drops to $~1\%$ when we increase the retained principal components number to 5. 

We further validate our PCA decomposition by examining its impact on the derived tomographic linear galaxy biases. Figure~\ref{fig:hod_pca_sigma_test} illustrates the standard deviations of the four tomographic biases as a function of the number of retained principal components, with the horizontal black dashed lines representing the true standard deviations derived from the full ensemble of HOD realizations. Retaining 5 principal components successfully recovers $98\%$ to $100\%$ of the true standard deviation. Including additional components initially introduces a slight overestimation. Although the total relative reconstruction error (Eq.\eqref{eq:pca_rms_error}) strictly decreases beyond 5 components, this transient excess likely arises from how the halo mass function, halo bias, and source redshift distributions differentially weight specific regions of the reconstructed HODs. Ultimately, as the number of components increases further, this excess vanishes, and the predicted standard deviations converge to the true values, limited only by residual numerical noise.

Based on the above tests we retain $n_{\rm pc,hod}=5$ principal components, giving five continuous amplitude coefficients. These continuous amplitude coefficients are taken as free parameters to sample in our MCMC. Their prior ranges are determined by the minimum and maximum values in the PCA solutions to the 2500 HOD realizations, plus a 50$\%$ extension beyond both ends.

\section{Assembly bias correction on the linear galaxy bias}
\label{appendix:assembly_bias}
In our derivation of the linear galaxy bias, the HOD is measured strictly as a function of the host halo mass, $M_h$. On the other hand, advanced empirical models like {\tt\string UniverseMachine} naturally incorporate more complex galaxy-halo connections. In standard halo models, the clustering of dark matter halos is assumed to be determined entirely by their mass. However, cosmological simulations reveal that at a fixed halo mass, the clustering amplitude also depends on secondary halo properties, such as formation time, concentration, and spin. This phenomenon is known as halo assembly bias \citep{Sheth2004, Gao2005, Wechsler2006, Gao2007, Croton2007, Dalal2008}.

Simultaneously, the physical properties of the galaxies residing within these halos, such as stellar mass, color, and star formation rate, are tightly coupled to the halo's mass accretion history. Because {\tt\string UniverseMachine} tracks these evolutionary histories, the resulting mock galaxies inherit these secondary correlations. This manifests as galaxy assembly bias in the mock catalog \citep{Zenter2014, Hadzhiyska2021}.

When we evaluate the linear galaxy bias using Eq.\eqref{eq:b1_equation_1}, we explicitly marginalize over all secondary halo properties. Consequently, the purely mass-dependent measured HOD inherently washes out the galaxy assembly bias present in the {\tt\string UniverseMachine} mock, typically resulting in an underprediction of the true clustering amplitude.

To quantify and correct for this missing assembly bias, we employ the halo-galaxy swap method or the shuffling technique \citep{Croton2007}. The objective of this method is to artificially erase the galaxy assembly bias from the simulation while perfectly preserving the mass-only HOD, $\langle N_{\rm tot}|M_h\rangle$. The mechanism proceeds as follows:

\begin{enumerate}
    \item We first divide all host dark matter halos in the {\tt\string Bolshoi-Planck} halo catalog into fine enough bins of virial mass, $M_{\rm vir}$.
    \item Within each mass bin, we detach the galaxy populations (both centrals and satellites) from their original host halos and randomly reassign them to different halos within the identical mass bin. During this swap, we retain the relative distances between the central galaxy and the host halo center, as well as those among central and satellite galaxies.
    \item We then measure the large-scale galaxy 2-point correlation function (2PCF) from the spatial distribution of this shuffled catalog using {\tt\string TreeCorr}\footnote{\url{https://rmjarvis.github.io/TreeCorr/_build/html/index.html}} \citep{Jarvis2004, Porth2024}, denoted as $w_{\rm swap}$.
\end{enumerate}
Because the swap occurs strictly at a fixed halo mass, the shuffled catalog retains the exact same halo mass function and the exact same $\langle N_{\rm tot}|M_h\rangle$ as the original {\tt\string UniverseMachine} catalog. However, because the galaxies have been randomly reassigned, any correlation between the galaxy properties and the secondary halo properties is completely removed.

By comparing the galaxy 2PCF measured from the true {\tt\string UniverseMachine} catalog ($w_{\rm UM}$), which contains the full assembly bias signature, to the 2PCF of the shuffled catalog ($w_{\rm swap}$), we can define an assembly bias correction ratio:
\begin{equation}
    \label{eq:assembly_bias_factor}
    f_{\rm AB} = \sqrt{\frac{w_{\rm UM}}{w_{\rm swap}}} \ .
\end{equation}
From this ratio, we select the scale-invariant component and isolate it as the contribution of assembly bias to the large-scale clustering amplitude. We then apply this correction factor to our HOD integration to yield the final, corrected linear galaxy bias at different redshifts:
\begin{equation}
    \label{eq:fab_corrected_b1}
    b_g(z) = f_{AB} \times \frac{1}{\bar{n}_g}\int {\rm d}M_h \frac{{\rm d}n}{{\rm d}M_h}b_h(M_h)\langle N_{\rm tot}|M_h / M_c(z)\rangle \ ,
\end{equation}
where the $b_g$ in the above Eq.\eqref{eq:fab_corrected_b1} is what we input to Eq.\eqref{eq:bg_projection}.

\begin{figure}[ht!]
    \centering
    \begin{subfigure}{0.48\textwidth}
        \centering
        \includegraphics[width=\textwidth]{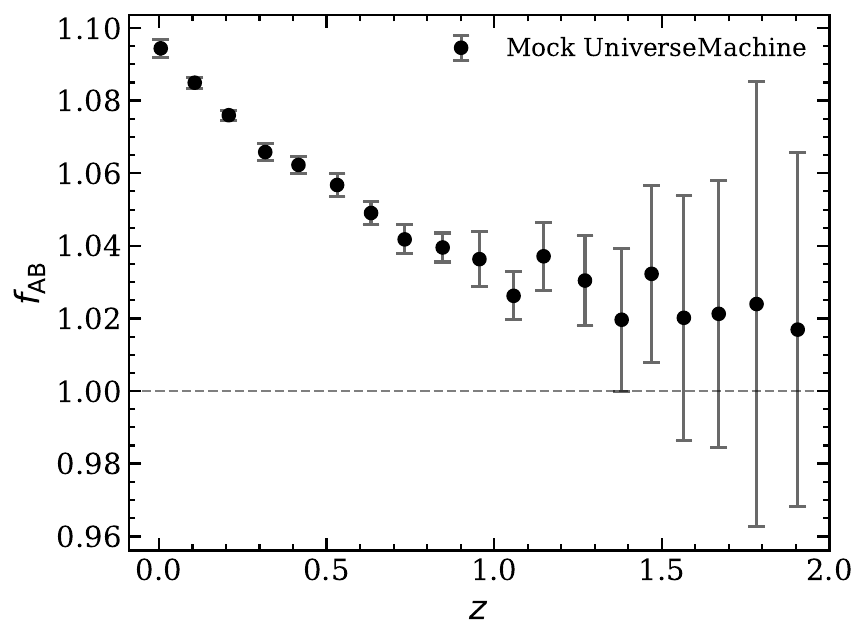}
        \caption{}
        \label{fig:f_ab_and_b1_2d_a}
    \end{subfigure}
    \hfill 
    \begin{subfigure}{0.48\textwidth}
        \centering
        \includegraphics[width=\textwidth]{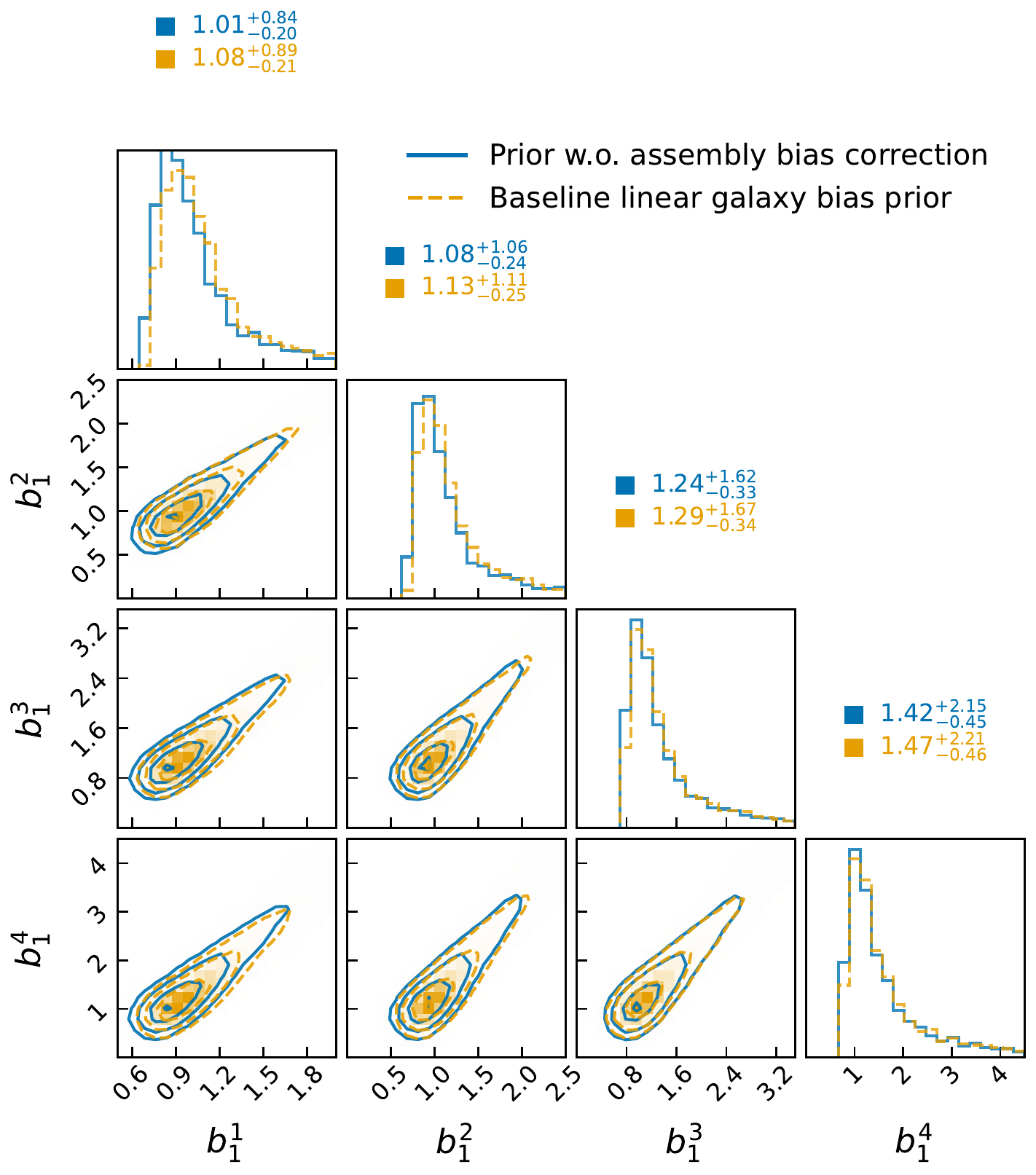}
        \caption{}
        \label{fig:f_ab_and_b1_2d_b}
    \end{subfigure}
    \caption{Panel (a): The assembly bias correction factor, $f_{\rm AB}$, extracted from 2500 mock source catalogs across the redshift range $0 < z < 2$. Black points denote the mean $f_{\rm AB}$ across all realizations, while gray error bars indicate the standard deviation, capturing the realization-to-realization spread. Panel (b): Marginalized prior distributions for the tomographic linear galaxy biases, illustrating the impact of the assembly bias correction. Yellow dashed contours incorporate both the assembly bias correction and all uncertainty sources detailed in Section~\ref{sec:hod_modeling}. Solid blue contours show the corresponding priors without the assembly bias correction. Values displayed above each column indicate the median and $1\sigma$ uncertainties for the respective distributions.}
    \label{fig:f_ab_and_b1_2d}
\end{figure}

For flux-limited and color-selected samples typical of the DES Y6 source catalog, $f_{\rm AB}$ generally deviates from unity. Because our source selection criteria often preferentially select galaxies residing in earlier-forming halos which are more strongly clustered than the average halo at a given mass, the inclusion of assembly bias typically increases the linear galaxy bias by a few percent ($f_{\rm AB} > 1$) as shown in Figure~\ref{fig:f_ab_and_b1_2d_a}.

In Figure~\ref{fig:f_ab_and_b1_2d_b}, we directly compute $b_1^i$ ($i=1,\ldots,4$) from the 2500 HOD realizations in a one-to-one combination with another 2500 randomly sampled cosmology and photo-$z$ uncertainty parameters from the priors shown in Table~\ref{tab:priors}. We then show the marginalized distributions of those 2500 $b_1^i$ ($i=1,\ldots,4$) values. Failing to account for this multiplicative offset would result in derived $b_1^i$ ($i=1,\ldots,4$) distributions that are systematically biased low as shown in the figure. In the context of a $2\times 2$-point or $3\times 2$-point cosmological analysis, an uncorrected, artificially low bias prior would force the cosmological inference to compensate by overestimating the clustering amplitude $\sigma_8$ or the structure parameter $S_8$. Therefore, applying the halo-galaxy swap correction ensures that our HOD-based methodology reproduces the true clustering physics of the simulated universe, safeguarding the downstream cosmological parameter inference. 

We note that this approach assumes the galaxy assembly bias predicted by {\tt\string UniverseMachine} both accurately reflects the underlying physics of galaxy formation and is independent of cosmology. Assessing the robustness of the former assumption against alternative hydrodynamical simulations with different sub-grid physics recipes is a systematic test that we leave for future work. Regarding the latter assumption, \cite{Contreras2021} demonstrated that the cosmological dependence of both halo and galaxy assembly bias is practically negligible. We therefore assume that any variation in $b_g(z)$ induced by cosmology-dependent galaxy assembly bias is subdominant compared to primary effects, such as the cosmological dependence of the halo mass function and linear halo bias. However, because a given level of galaxy clustering in {\tt\string UniverseMachine} can be produced by a combination of the typical host halo mass and the satellite fraction, altering the typical halo mass under a different cosmology requires a compensating shift in the satellite fraction to match observed clustering, thereby modifying the measured assembly bias contribution. Quantifying the resulting uncertainty in the galaxy assembly bias requires running {\tt\string UniverseMachine} across a wider suite of cosmologies, which is beyond the scope of this work. 

\section{The impact of cosmological background on the halo occupation distribution}
\label{appendix:hod_cosmo_dependence}

In this appendix, we briefly investigate the impact of cosmological background on the HODs, andshui we would like to refer the reader to Section~4.4 of \cite{Salcedo2025} for further relevant discussion on this topic. To achieve this purpose, we utilize the hydrodynamical simulations {\tt\string CAMELS} \footnote{\url{https://camels.readthedocs.io/en/latest/index.html}} \citep{CAMELS_presentation, CAMELS_DR1, CAMELS_DR2, CAMELS_DR3} with its {\tt\string IllustrisTNG} suite and subgrid physics model at $z=0$. The simulation box is of size 50 Mpc/h with $512^3$ dark matter plus $512^3$ initial fluid elements. Within the {\tt\string IllustrisTNG} suite, we use the specific {\tt\string 1P} set whose realizations vary on a single cosmological or astrophysical parameter. The varying cosmological parameters include $\{\Omega_{\rm m}, \sigma_8, \Omega_{\rm b}, h, n_s\}$ with their fiducial values at $\{0.3, 0.8, 0.049, 0.6711, 0.9624\}$ respectively.

\begin{figure}[ht!]
    \centering
    
    \begin{subfigure}[b]{0.48\textwidth}
        \centering
        \includegraphics[width=\textwidth]{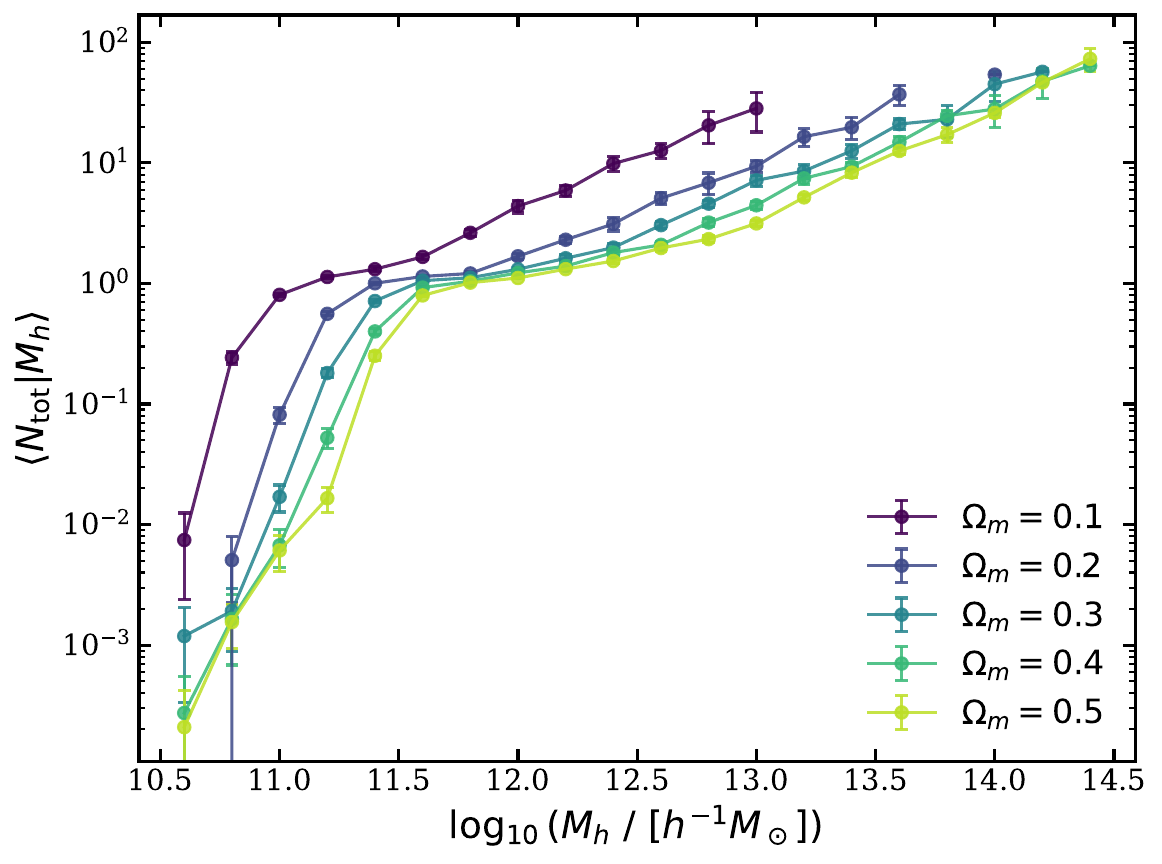}
        \caption{}
        \label{fig:hod_vary_om}
    \end{subfigure}
    \hfill
    \begin{subfigure}[b]{0.48\textwidth}
        \centering
        \includegraphics[width=\textwidth]{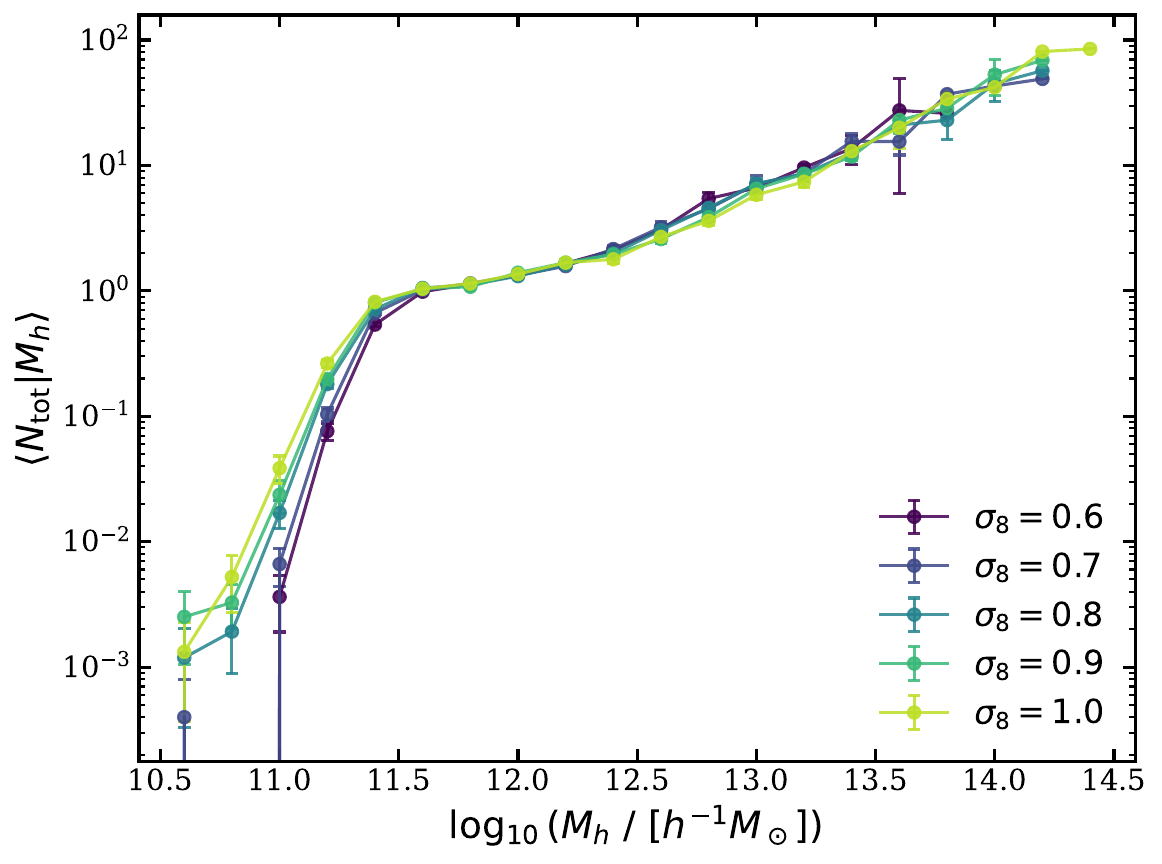}
        \caption{}
        \label{fig:hod_vary_sig8}
    \end{subfigure}
    
    \vspace{1em} 
    
    \begin{subfigure}[b]{0.48\textwidth}
        \centering
        \includegraphics[width=\textwidth]{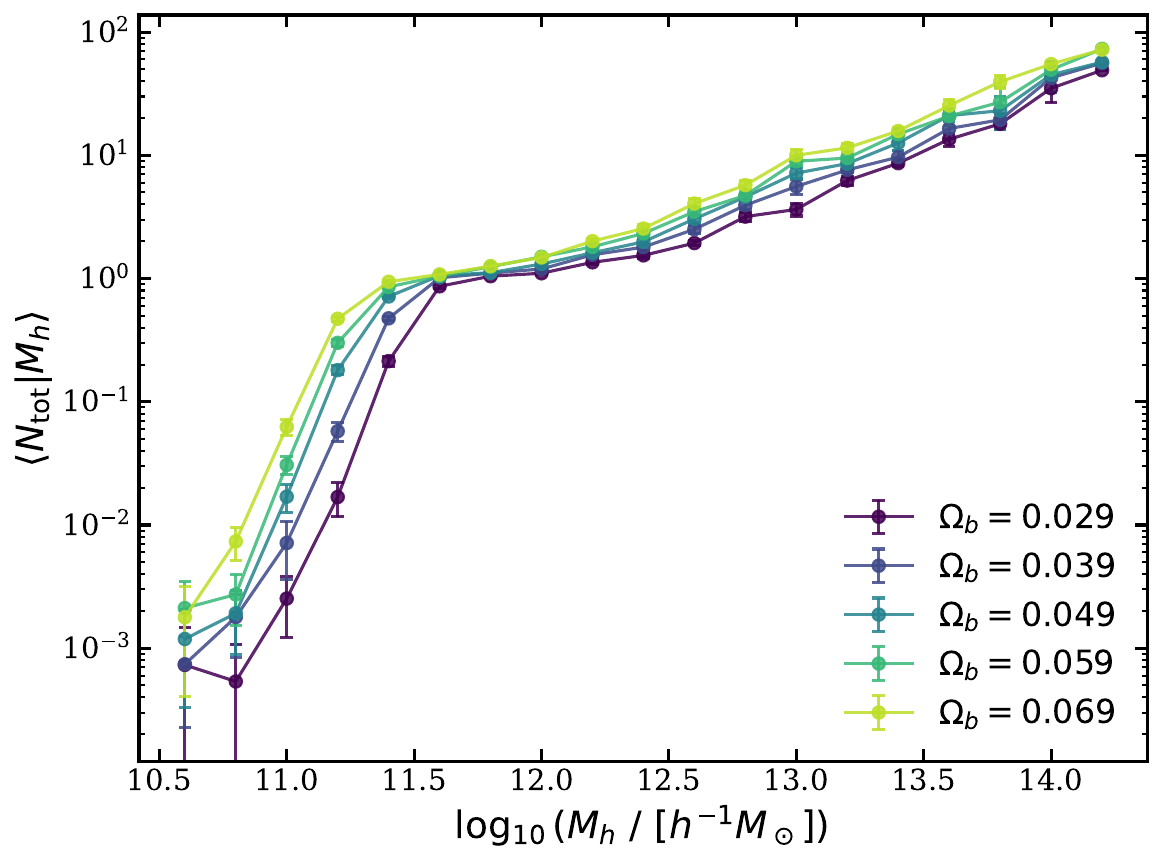}
        \caption{}
        \label{fig:hod_vary_ob}
    \end{subfigure}
    \hfill
    \begin{subfigure}[b]{0.48\textwidth}
        \centering
        \includegraphics[width=\textwidth]{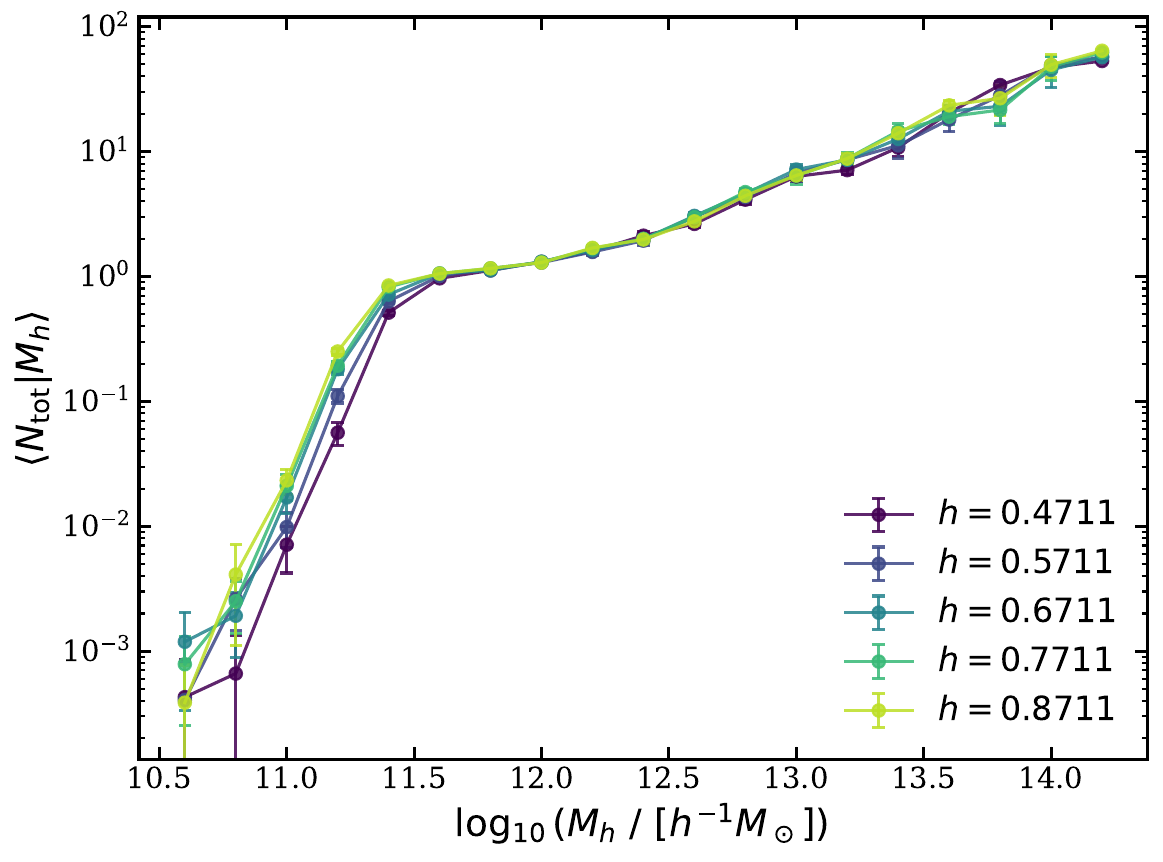}
        \caption{}
        \label{fig:hod_vary_h}
    \end{subfigure}
    
    \vspace{1em} 
    
    \begin{subfigure}[b]{0.48\textwidth}
        \centering
        \includegraphics[width=\textwidth]{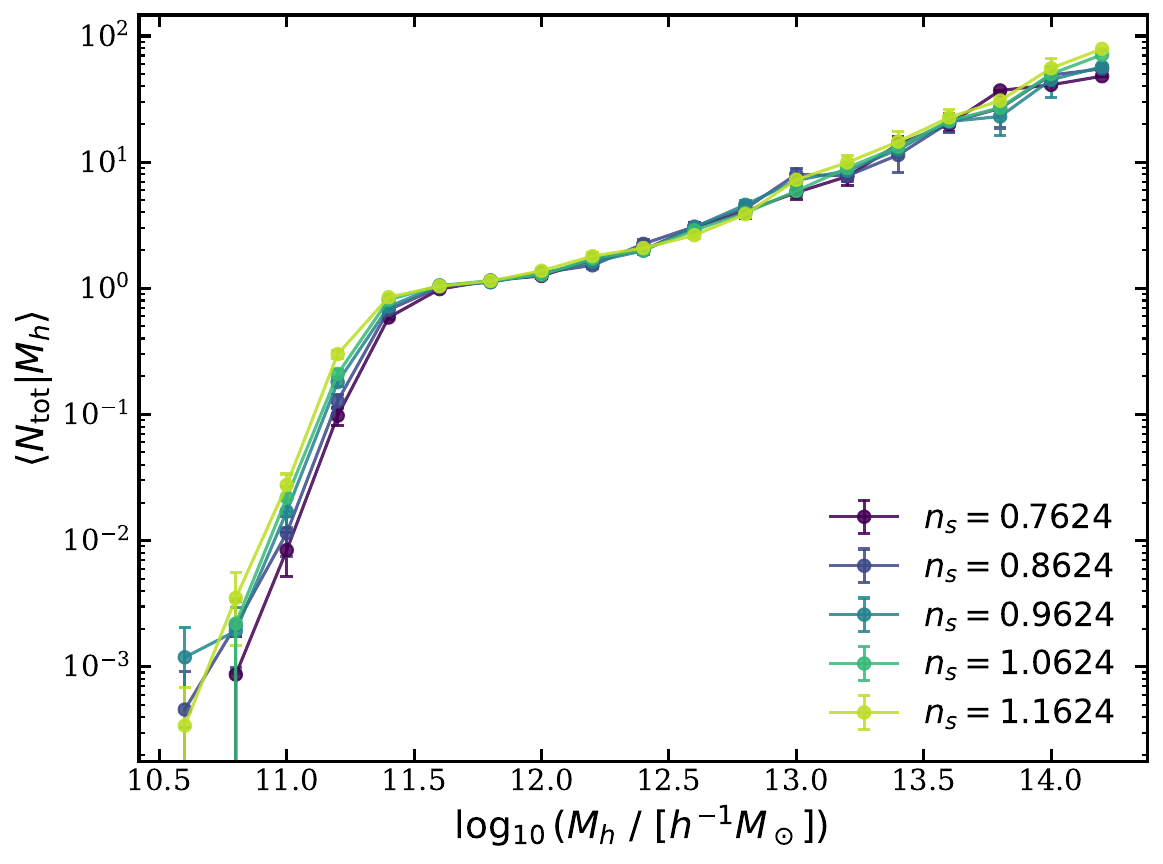}
        \caption{}
        \label{fig:hod_vary_ns}
    \end{subfigure}
    
    \caption{HOD measurements from {\tt\string CAMELS} hydrodynamical simulations with the {\tt\string IllustrisTNG} suite and subgrid physics model at $z=0$. From panel (a) to (e), we vary a single cosmological parameter iteratively and show the corresponding variation of total halo occupation. In all panels, the other cosmological and subgrid physics parameters are fixed to fiducial values. The error bars are estimated from jackknife method using 27 cubic sub-volumes.}
    \label{fig:hod_cosmo_dependece}
\end{figure}

In Figure~\ref{fig:hod_cosmo_dependece}, we show measurement of HODs from those simulations with one cosmological parameter varying iteratively. Meanwhile, all the other cosmological and subgrid physics model parameters are fixed to their fiducial values. In other words, the HOD variations observed in each panel of Figure~\ref{fig:hod_cosmo_dependece} come solely from the impact of that specific cosmological background parameter. We adopt a minimum halo mass cut of $10^9$ ${\rm M}_{\odot}/h$ across all our measurements. 

The $\langle N_{\rm tot}\vert{}M_h\rangle$ variations illustrated in Figure~\ref{fig:hod_cosmo_dependece} broadly fall into two categories: those driven by $\{\Omega_{\rm m}, \Omega_{\rm b}\}$ and those driven by $\{\sigma_8, h, n_s\}$. Variations in $\{\Omega_{\rm m}, \Omega_{\rm b}\}$ primarily shift the overall amplitude of $\langle N_{\rm tot}\vert{}M_h\rangle$ without significantly altering its shape, meaning that the same total occupation number can be achieved at different host halo masses depending on these parameters. This behavior is governed by the cosmic baryon fraction, $f_{\rm b} = \Omega_{\rm b}/\Omega_{\rm m}$, which dictates the initial gas mass available to a collapsing structure. For a larger $f_{\rm b}$, a halo of a fixed total mass contains a greater absolute mass of baryonic fuel. Consequently, the halo exhibits a higher integrated star formation efficiency, increasing the probability that both its central and satellite galaxies will surpass a given survey's observational thresholds \citep{Zenter2014, Zhai2019}.

Increasing $\{\sigma_8, h, n_s\}$ slightly shifts the characteristic host halo mass required to host a central galaxy to lower values, thereby elevating $\langle N_{\rm cen}\vert{}M_h\rangle$ in the mass transition region while leaving the satellite galaxy component approximately invariant. This occurs because increasing any of these three parameters raises $\sigma(M_h^{\rm low})$, the amplitude of density fluctuations on low-mass halo scales: a larger $n_s$ tilts the primordial power spectrum toward smaller physical scales, a larger $h$ shifts the power spectrum turnover to smaller scales, and a larger $\sigma_8$ uniformly scales the overall spectrum amplitude. A higher $\sigma(M_h^{\rm low})$ implies that halos of a given mass assembled earlier in cosmic time, granting them a longer duration to grow massive central galaxies that satisfy observational selection criteria. The invariance of the satellite component results from two competing evolutionary mechanisms. While subhalos that form earlier are subjected to prolonged tidal stripping and merging, therefore reducing their survival rate \citep{Gao2004}, the satellites that do survive tend to be intrinsically more massive and stellar-rich, increasing the fraction that pass observational mass cuts. These two opposing effects effectively cancel each other out, fixing the satellite occupation distribution against variations in $\{\sigma_8, h, n_s\}$.  

From Figure~\ref{fig:hod_cosmo_dependece}, we can observe that the variations in $\langle N_{\rm tot}|M_h\rangle$ caused by $\{\sigma_8, h, n_s\}$ are sub-dominant compared to the shift from changing $\{\Omega_{\rm m}, \Omega_{\rm b}\}$. As a leading order approximation, we introduce the background cosmology dependence of HODs in our work through the shift scaled by the halo characteristic collapse mass $M_c(z)$ as shown in Figure~\ref{fig:measured_hod}. This normalization factor is in direct proportion to $\{\Omega_{\rm m}, \Omega_{\rm b}\}$, which can absorb the scaling caused by these two parameters as discussed above. Besides, it captures the effect that other cosmology parameters such as $h$, $n_s$ entering the transfer function can relocate the crossing of $\sigma(M, z) = \delta_c$ given the same $\Omega_{\rm m}$ value. It also captures the redshift-dependent growth response, so that $\langle N_{\rm tot}|M_h\rangle(z)$ is shifted differently at different redshift slices considering the full expansion history under a given cosmology background.

A more rigorous approach can involve repeating our mock source catalog construction using {\tt\string UniverseMachine} catalogs based on N-body simulations with varying cosmological parameters. An emulator could then be trained to interpolate between the HODs measured from these distinct mock catalogs. However, this requires much more computational cost and is beyond the scope of the current work. We will leave it for future investigation.

\section{Contributors to the photo-z self-calibration in the lens-equal-source analyses}
\label{appendix:photo-z_self_calibration}
\begin{figure}[ht!]
    \centering
    
    \begin{subfigure}{0.48\textwidth}
        \centering
        \includegraphics[width=\textwidth]{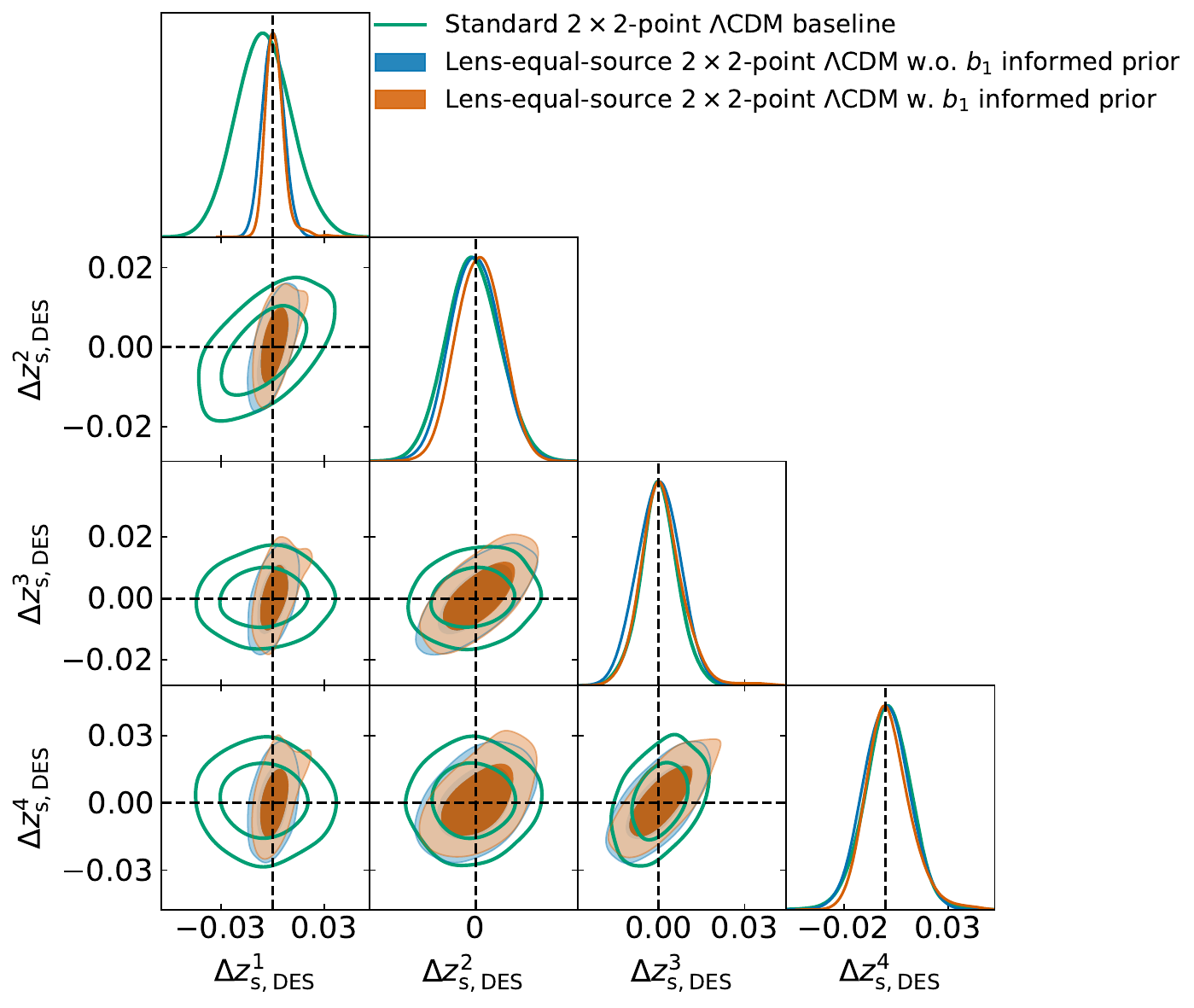}
        \caption{}
        \label{fig:sub1}
    \end{subfigure}
    \hfill 
    \begin{subfigure}{0.48\textwidth}
        \centering
        \includegraphics[width=\textwidth]{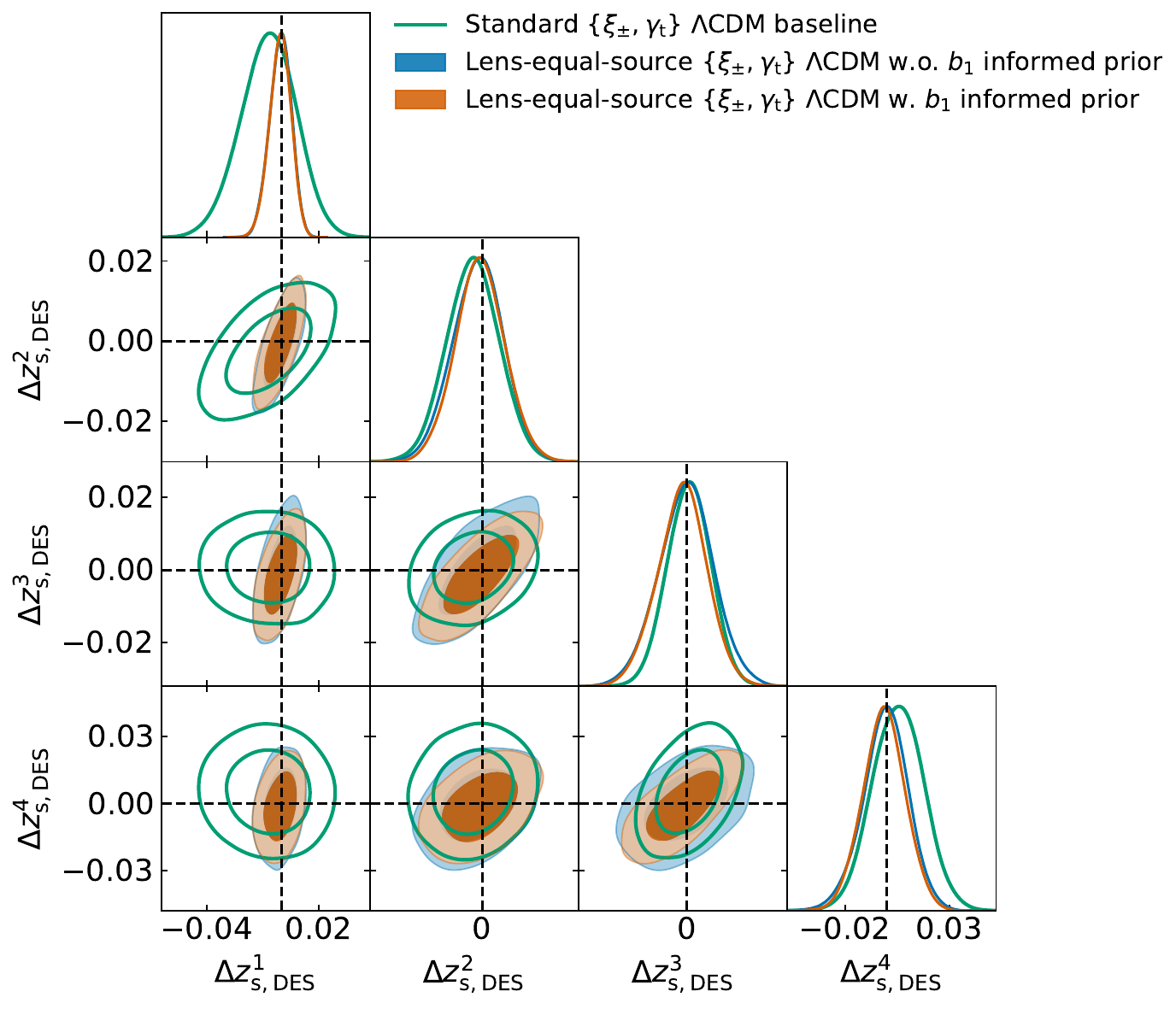}
        \caption{}
        \label{fig:sub2}
    \end{subfigure}
    
    \vspace{1em} 
    
    \begin{subfigure}{0.48\textwidth}
        \centering
        \includegraphics[width=\textwidth]{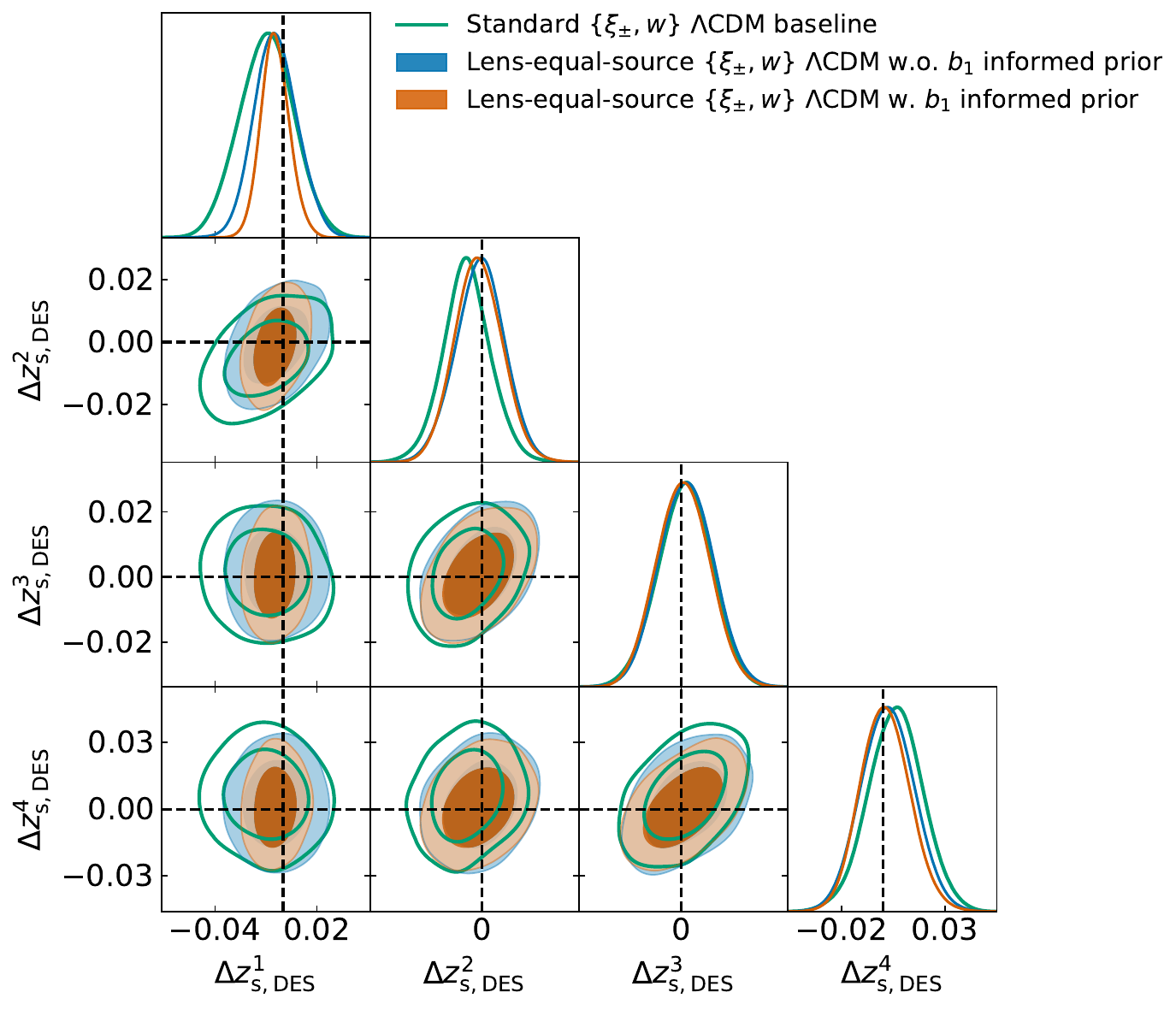}
        \caption{}
        \label{fig:sub3}
    \end{subfigure}
    
    \caption{Investigation of the contributors to the photo-z uncertainty parameters' self-calibration. All three panels show the marginalized posteriors over the four source photo-z shift parameters. In all three panels, green solid line contours represent the standard setup (with separated lens and source samples), blue filled contours denote the lens-equal-source setup without the informed priors on $b_1$ and the orange filled contours represent the lens-equal-source setup with the informed priors on $b_1$. Panel (a) exhibits the results from the $2\times 2$-point analysis, panel (b) exhibits the results from combining $\xi_{\pm}$ and $\gamma_{\rm t}$ and panel (c) exhibits the results from combining $\xi_{\pm}$ and $w$. Intersections of the black dashed lines mark the fiducial parameter values.}
    \label{fig:photo-z_self_calibration}
\end{figure}

In this appendix, we investigate the photo-$z$ self-calibration effect shown in Figure~\ref{fig:3x2pt_lambdacdm_nuisance}. Specifically, we aim to determine which summary statistic in the lens-equal-source $3\times 2$-point analysis primarily drives this effect. We perform the test by sampling the posteriors under the following three cases: (i) the $2\times 2$-point which contains the galaxy-galaxy lensing $\gamma_{\rm t}$ and galaxy clustering $w$; (ii) the cosmic shear $\xi_{\pm}$ plus galaxy-galaxy lensing $\gamma_{\rm t}$ and (iii) the cosmic shear $\xi_{\pm}$ plus galaxy clustering $w$.

In all three cases, we sample the posteriors using both the standard setup (with separated lens and source samples) and the lens-equal-source setup. We show the results in Figure~\ref{fig:photo-z_self_calibration} where we exhibit the marginalized posteriors over the four source photo-z shift parameters. 

Panel (a) demonstrates that discarding $\xi_{\pm}$ from the data vector does not impact the $\Delta z_{\rm s, DES}^i$ self-calibration. The posteriors for $\Delta z_{\rm s, DES}^i$ in the standard analysis recover the priors, while the lens-equal-source posteriors remain quantitatively consistent with the results shown in Figure~\ref{fig:3x2pt_lambdacdm_nuisance}. We therefore conclude that $\xi_{\pm}$ does not drive the $\Delta z_{\rm s, DES}^i$ self-calibration in the lens-equal-source analysis. In panel (b), we exclude $w$ from the data vector and observe a self-calibration effect similar to that in panel (a), indicating that $\gamma_{\rm t}$ dominates the calibration. To verify this, we remove $\gamma_{\rm t}$ from the data vector in panel (c), which significantly degrades the self-calibration, particularly for $\Delta z_{\rm s, DES}^1$. The residual calibration in this panel suggests that while $w$ partially contributes to the redshift constraints, it is not as decisive as $\gamma_{\rm t}$.

Having established $\gamma_{\rm t}$ as the primary driver of this effect, we can explain the variation in self-calibration strength across tomographic bins. This variation is tied to the allowed cross-bin configurations for $\gamma_{\rm t}$ in the lens-equal-source setup. For the lowest-redshift tomographic bin, all higher-redshift bins serve as valid background sources, maximizing the available $\gamma_{\rm t}$ information. Conversely, for higher-redshift lens bins, the subset of available background sources is substantially reduced. This diminishes the $\gamma_{\rm t}$ signal-to-noise ratio, thereby weakening the self-calibration of the corresponding $\Delta z_{\rm s, DES}^i$ parameters.


\bibliography{sample701}{}
\bibliographystyle{aasjournalv7}



\end{document}